\documentclass{aa}

\usepackage{graphicx}
\usepackage{txfonts}
\usepackage{xcolor}
\usepackage{amsmath}
\usepackage{float}
\usepackage{subcaption}
\usepackage{multirow}
\usepackage{array}
\usepackage{longtable}
\usepackage{pdflscape}
\usepackage{hyperref}

\hypersetup{
    colorlinks,
    linkcolor={red!50!black},
    citecolor={blue!50!black},
    urlcolor={green!80!black}
}

\begin{document}

\title{Direct classification of stellar evolutionary stages from fundamental stellar parameters}

\author{P. Figueira\inst{1}\corrauth{pedro.figueira@iaa.es},
        M. S. Cunha\inst{2}\email{mcunha@astro.up.pt} and
        R. Luque\inst{1}\email{rluque@iaa.es}}

\institute{Instituto de Astrof\'{i}sica de Andaluc\'{i}a-CSIC, Glorieta de la Astronom\'{i}a s/n, E-18008 Granada, Spain
        \and
        Instituto de Astrofísica e Ciências do Espaço, Universidade do Porto, CAUP, Rua das Estrelas, PT4150-762, Porto, Portugal
        }

\date{Received 03 September 2026 / Accepted 01 December 2026}

\abstract
{}
{We present a simple method to classify stellar evolutionary stages using fundamental stellar parameters alone.}
{We used the stellar mass, radius, and effective temperature to estimate $\Delta\nu$ and $\nu_{\rm max}$ from standard asteroseismic scaling relations, and we defined evolutionary stage transitions using mass-dependent calibrations based on evolutionary tracks. We applied the method to \textit{Gaia} DR3 star data for objects in the 1--2\,M$_\odot$ mass range, adopting a BaSTI reference model. The robustness of the classification was assessed through propagated stellar-parameter uncertainties and the verification of a potentially different classification using alternative evolutionary models.}
{The method reproduces the expected evolutionary sequence from the main sequence through the subgiant transition and onto the red-giant branch, with classifications consistent with their locations in the colour--magnitude and Kiel diagrams. Comparisons with independent asteroseismic samples show excellent agreement between the predicted and measured global seismic parameters, and overall agreement in evolutionary classification, although the latter is limited by the small number of independently classified stars in our mass range. The method is very sensitive to the accuracy achieved on the stellar mass, as it both propagates to the calculation of asteroseismic parameters and shifts the transition frequencies between classes.}
{Our method and associated \texttt{python} package \texttt{seca} provide a fast, first-order evolutionary classification from fundamental stellar parameters, which is particularly useful when detailed asteroseismology is unavailable. The method was designed for exoplanet campaign planning, but can be applied whenever a coarse evolutionary classification could be informative.}


\titlerunning{Stellar classification from fundamental parameters}
\authorrunning{P. Figueira}

\maketitle

\nolinenumbers

%-------------------------------------------------------------------

\section{Introduction}

The classification of stars into different evolutionary stages is often done using diagnostic tools such as the Hertzsprung–Russell (HR) diagram, the Kiel diagram, or color--magnitude diagrams (CMDs). Evolutionary categories can be assigned by comparing stellar loci with empirical or model-based boundaries in these diagrams \cite[e.g.,][]{GodoyRivera25}. Such classifications become less secure for stars located near the transitions between evolutionary stages, and classification requires the careful treatment of effects such as interstellar extinction and unresolved binaries \citep[see e.g.,][]{GaiaCollaboration18, DalTio21}.

In stark opposition, asteroseismology enables the classification of stellar evolutionary stages by directly probing the internal structure of stars \citep[for a review see][]{GarciaBallot19}. Main-sequence stars with masses similar to the Sun exhibit almost exclusively pressure ($p$) modes. Their oscillation spectrum is characterized by the large frequency separation, $\Delta\nu$, determined primarily by the acoustic cavity of the stellar envelope. As hydrogen is exhausted in the core, the star enters the subgiant phase. The core contracts while the envelope expands, which creates two distinct oscillation cavities: an outer cavity that supports the aforementioned pressure modes and an inner cavity that supports gravity ($g$) modes. The detection of mixed modes from the coupling of these cavities is considered the hallmark of the onset of the subgiant phase \citep{Cunha07}. In contrast, the transition from the subgiant phase to the red giant branch is not marked by a single seismic diagnostic. In practice, classification is done by using a combination of $\Delta\nu$, the frequency of maximum oscillation power, $\nu_{\mathrm{max}}$, and the detailed properties of the mixed-mode spectrum.
The quantities $\Delta\nu$ and $\nu_{\mathrm{max}}$ are directly connected to the fundamental stellar parameters through well-established scaling relations \citep{Kjeldsen95, Chaplin13}, and their use to define evolutionary boundaries is therefore physically grounded.

We present a simple method for stellar classification of main sequence (MS), subgiant (SG) or red-giant branch (RGB) stars using fundamental parameters. It is designed for the mass range of 1--2\,M$_\odot$, and to be used with \textit{Gaia} data as a starting point, when dedicated measurements are not available. The main scientific aim is to inform exoplanet studies. SG and low-luminosity RGB stars show low levels of intrinsic radial-velocity variability among evolved stars \citep[e.g.,][]{Yu18,Luhn20}, a property explored in a large number of works over the last two decades \citep[e.g.,][]{Johnson07, Wolthoff22, Figueira26}. In parallel, a definition of the evolutionary boundaries is useful for studies of planet properties as a function of stellar evolutionary stage \citep[e.g.,][]{Temmink23,Bryant25}.
We present the method together with a supporting \texttt{Python} package and compare the resulting classifications with those using HR or CMD diagrams and asteroseismology. We conclude on the limitations and potential applications of this framework, including beyond exoplanet surveys.

%-------------------------------------------------------------------

\section{Method}

Classification requires the stellar mass, $M$, radius, $R$, and effective temperature, $T_{\mathrm{eff}}$, as inputs and is performed in three steps:

\begin{enumerate}
    \item compute the asteroseismic quantities $\Delta\nu$ and $\nu_{\mathrm{max}}$ using the standard scaling relations;
    \item determine the transition frequencies separating the MS, SG, and RGB evolutionary stages;
    \item compare the computed values of $\Delta\nu$ and $\nu_{\mathrm{max}}$ with the transition frequencies to classify the star as a MS, SG, RGB, or a transition object.
\end{enumerate}

To compute $\Delta\nu$ and $\nu_{\mathrm{max}}$ we use the standard asteroseismic scaling relations

\begin{equation}
\Delta\nu
=
\Delta\nu_{\odot}
\left(\frac{M}{M_{\odot}}\right)^{1/2}
\left(\frac{R}{R_{\odot}}\right)^{-3/2},
\end{equation}

\begin{equation}
\nu_{\max}
=
\nu_{\max, \odot}
\left(\frac{M}{M_{\odot}}\right)
\left(\frac{R}{R_{\odot}}\right)^{-2}
\left(\frac{T_{\mathrm{eff}}}{T_{\mathrm{eff},\odot}}\right)^{-1/2}.
\end{equation}

We refer the reader to \citet{Figueira25} for a recent discussion of their applicability and to the original references for their derivation.

We adopt the solar reference values $\Delta\nu_\odot = 135.1\pm0.1~\mu$Hz and $\nu_{\rm max,\odot}=3090\pm30~\mu$Hz \citep{Huber11}, derived from observations by the Variability of solar IRradiance and Gravity Oscillations (VIRGO) instrument aboard the Solar and Heliospheric Observatory (SOHO). We propagate the quoted uncertainties on the solar reference values together with those of the stellar mass, radius, and effective temperature when estimating the uncertainties on $\Delta\nu$ and $\nu_{\rm max}$. The corresponding fractional uncertainties in the solar reference values are then 0.07\% and 1.0\%, respectively. We note that, unlike $\Delta\nu_\odot$, the solar reference value of $\nu_{\rm max}$ is not uniquely defined and can depend on the observing instrument, analysis methodology, and phase of the solar activity cycle, with variations of approximately $10$--$30~\mu$Hz reported in the literature \citep[e.g.,][]{Howe20}. We therefore regard the adopted $\nu_{\rm max,\odot}$ value primarily as a reference calibration consistent with the adopted methodology rather than as a precisely defined physical constant.

Asteroseismic studies based on \textit{Kepler} observations have enabled the estimation of the frequencies associated with the MS--SG and SG--RGB transitions \citep[see e.g.,][]{Bedding10, Huber11, Yu18}. 
Frequently adopted thresholds are $\Delta\nu \simeq 50$ and $20\,\mu$Hz for the MS--SG and SG--RGB transitions, respectively, and $\nu_{\rm max} \simeq 800$ and $250\,\mu$Hz.
These values are only approximate since as it has long been recognized that the transition frequencies depend on stellar mass, as illustrated by \citet[][Fig.~2]{Mosser14}.

To quantify the dependence of the transition frequencies on stellar mass, we calibrated the evolutionary boundaries using both BaSTI \citep{Hidalgo18} and MIST \citep{Choi16,Dotter16} evolutionary tracks (see Appendix~\ref{App:trans_coeffs}). The BaSTI calibration shows a greater sensitivity to the adopted model physics than the corresponding MIST calibration, while the offset between the BaSTI and MIST reference models is comparable to the internal MIST model-to-model variations. In a nutshell, changes in the treatment of core overshooting, atomic diffusion, and chemical composition can produce differences of up to $\sim14\,\mu$Hz in $\Delta\nu$ and $\sim400\,\mu$Hz in $\nu_{\rm max}$ relative to the reference calibration. We adopt the reference BaSTI model to be consistent with the models adopted by \textit{Gaia} FLAME that we also use. However, alternative BaSTI models are evaluated separately to assess the sensitivity of the resulting classification to the adopted stellar-evolution physics that can introduce an effect on the classification.

We propagate the uncertainties in the stellar parameters and solar-reference quantities to the derived seismic quantities (see Appendix~\ref{App:uncertainties}) and assess the robustness of the classification by evaluating the effect of their $2\sigma$ uncertainties on $\Delta\nu$ and $\nu_{\max}$, while retaining the reference BaSTI calibration.

Finally, the evolutionary thresholds defined for each asteroseismic parameter are applied independently to the values of $\Delta\nu$ and $\nu_{\mathrm{max}}$ calculated with Eqs. 1 and 2. The thresholds are mass-dependent by construction, and each parameter provides an independent classification into the three evolutionary stages MS, SG, or RGB. The two classifications are then combined following the ordered sequence MS $\rightarrow$ SG $\rightarrow$ RGB. When the two classifications agree, that evolutionary stage is assigned. When they differ, they are assigned to the intermediate transition (MS + SG are assigned to the MS--SG transition, while SG + RGB are assigned to the SG--RGB transition); when one parameter indicates MS and the other RGB, the object is assigned to SG.

%-------------------------------------------------------------------

\section{Application to \textit{Gaia} DR3 data and consistency checks of classified data}

We apply this method to \textit{Gaia} DR3 \citep{GaiaCollaboration16, GaiaCollaboration23}, a vast dataset that provides a large number of stellar parameters and associated quality controls. Importantly, DR3 provides stellar masses and radii from the FLAME analysis, based on BaSTI isochrones, together with quality flags. 

We first define a common set of criteria to select bright stars with precise stellar parameters within our targeted mass range. We restrict the sample to FLAME solutions with \texttt{flags\_flame}=\texttt{00} or \texttt{01} \citep{Creevey23}. The first character of this two-character flag identifies the quality of the FLAME mass and age determination; a value of \texttt{1} indicates giant stars for which the mass and age should be considered uncertain at the $20$--$30\%$ level, and these solutions were therefore excluded from our validation.

We then apply separate selection criteria to define three test samples according to their expected evolutionary state, based on fundamental stellar parameters: unconstrained, main-sequence, and evolved-star samples. The evolved-star sample is defined using conventional criteria to select SG and low-luminosity RGB stars. Table\,\ref{Tab:GaiaQuery} lists the criteria used.

\begin{table}[h]
\centering
\small
\caption{Gaia DR3 selection criteria used to construct the samples.}\label{Tab:GaiaQuery}
\begin{tabular}{ll}
\hline
Criterion & Selection \\
\hline
Apparent brightness & G\,$<$\,12 \\
Astrometry quality & $\varpi/\sigma_\varpi>10$, RUWE$<1.4$ \\
FLAME quality & \texttt{flags\_flame} = \texttt{00} or \texttt{01} \\
 & finite \texttt{flame} masses and radii \\
Distance precision & $\sigma_d/d<10\%$ \\
Surface gravity precision & $\sigma_{\log g}<0.1$ dex \\
Mass & $1<M<2.0$ M$_\odot$ \\
\hline
Unconstrained & $3700<T_{\rm eff}<8300$\,K \\
Main sequence & $M_G>3.0, 3800<T_{\rm eff}<8000$\,K \\
& $\log g>4.0$\\
Evolved stars & $M_G<3.0$, $T_{\mathrm{eff}} < 7000$\,K \\
& $2.8<\log g<3.8$\\
\hline
\end{tabular}
\end{table}

We applied our classification method to the three selected samples. The resulting samples contain $\sim$589\,000 stars in the unconstrained sample, $\sim$309\,000 in the main-sequence one, and $\sim$52\,000 in the evolved one. Applying the classification to the unconstrained sample yields 85.7\% MS stars and 13.5\% SG stars, with only 0.3\% classified as SG--RGB or RGB. The main-sequence sample gives a very similar distribution, with 86.1\% MS and 13.7\% SG stars, while only 0.2\% are assigned to the SG--RGB transition and none to the RGB. This close agreement indicates that the reference classification produces a stable separation of the dominant unevolved and early-evolved populations.

The evolved sample shows a broader distribution, with 75.0\% classified as MS, 19.1\% as SG, 1.2\% as SG--RGB, and 1.7\% as RGB. Thus, only 22.0\% of the stars selected as evolved from their \textit{Gaia} stellar parameters are classified as SG or more evolved. This difference illustrates that an evolutionary selection based on individual Gaia stellar parameters does not map directly onto the (mass-dependent) seismic classification provided by our method. The median offset between FLAME- and GSP-Phot-derived surface gravities is small in all three samples ($+0.061$ dex for the evolved sample, compared with $+0.030$ dex and $+0.039$ dex for the main-sequence and unconstrained samples, respectively). This suggests that systematic differences between these two estimates are unlikely to explain the discrepancy, which is consistent with the fact that a fixed $\log g$ selection does not map directly onto the mass-dependent seismic evolutionary boundaries.

For a more illustrative consistency check, we used the FLAME evolutionary stage parameter \texttt{evolstage\_flame}\footnote{\url{https://gea.esac.esa.int/archive/documentation/GDR3/Gaia_archive/chap_datamodel/sec_dm_astrophysical_parameter_tables/ssec_dm_astrophysical_parameters.html}} to filter the \textit{evolved} star sample according to specific thresholds, as presented in Table~\ref{Tab:FLAMEstage_seca}. The correspondence with the classification is clear: stars at lower evolutionary stages are predominantly classified as MS, while those at higher stages are overwhelmingly classified as SG or more evolved. In particular, all stars with $350<\texttt{evolstage\_flame}<390$ are classified as MS, whereas $96.8\%$ of those with $450<\texttt{evolstage\_flame}<500$ are classified as SG, SG--RGB, or RGB. The intermediate range shows the expected transition. We thus have a coherent correspondence between the FLAME evolutionary sequence and the seismic classification.

\begin{figure*}
    \centering
    \includegraphics[width=\textwidth]{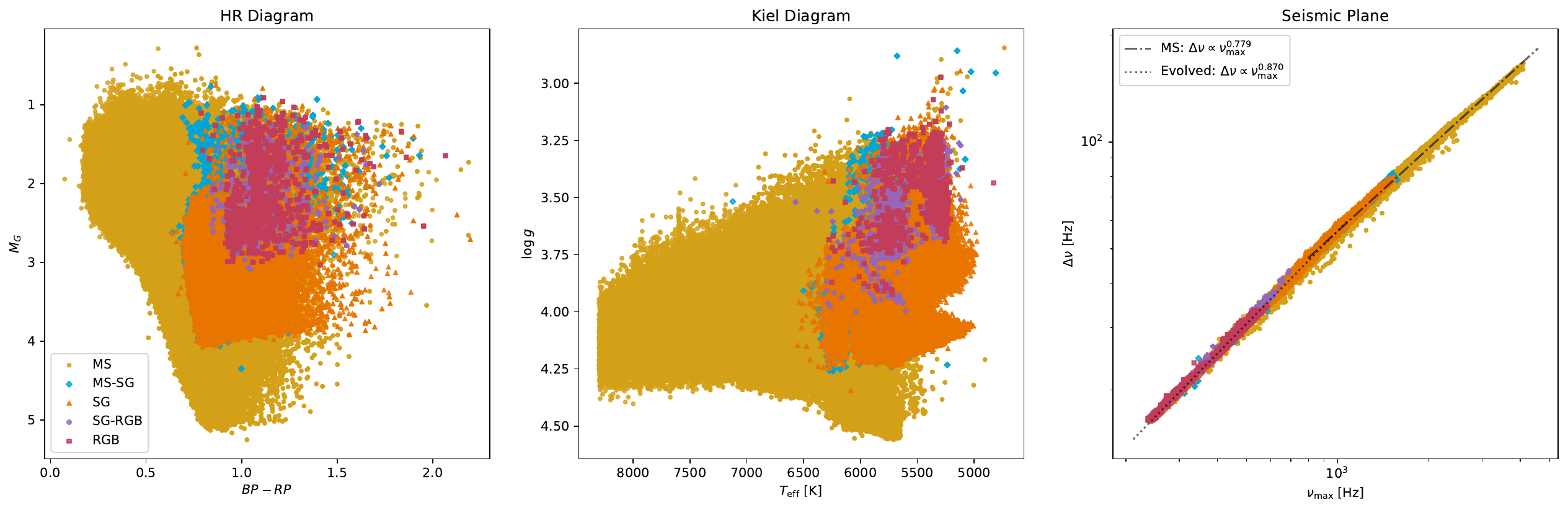}
    \caption{HR, Kiel and seismic diagrams for the selected samples colored according to the seismic classifications.}
    \label{fig:hrkiel}
\end{figure*}

The samples were further examined in the HR and Kiel diagrams. The HR diagram was constructed from the \textit{Gaia} DR3 absolute magnitudes and $BP-RP$ colours, while the Kiel diagram uses effective temperature and surface gravity. We also show the distribution in the $\Delta\nu$--$\nu_{\max}$ plane. The three representations are shown in Fig.\,\ref{fig:hrkiel}. The classifications follow the expected evolutionary loci in both the HR and Kiel diagrams.
In the $\Delta\nu$--$\nu_{\max}$ plane, the apparent slope depends on the stellar-parameter distribution of the sample. Restricting the fits to stars whose \textit{Gaia} selection and classification identify the same broad evolutionary regime, we find $\Delta\nu\propto\nu_{\max}^{0.779}$ for the main-sequence sample and $\Delta\nu\propto\nu_{\max}^{0.870}$ for the evolved sample. The canonical exponent of $3/4$ is expected from the standard asteroseismic scaling relations when mass and effective temperature are approximately constant \citep[e.g.,][]{Huber11, Mosser12}. The steeper slope of the evolved population can be explained by its different distributions in mass and effective temperature. Details of this comparison are given in Appendix~\ref{App:dnu_numax}. The MS slope is also consistent with the empirical $0.772\pm0.005$ relation reported by \citet{Stello09}. 

As an external consistency check, we cross-matched our Gaia DR3 samples with the CMD-based classifications of \cite{GodoyRivera25}. We excluded stars with non-zero values of the catalog's union of binary flags, leaving 2865, 1348, and 236 stars in the unconstrained, main-sequence, and evolved samples, respectively. For stars classified by \cite{GodoyRivera25} as either dwarf or subgiant, our corresponding classifications (MS and SG, respectively) agree for 95.0\% of the unconstrained sample and 94.7\% of the main-sequence sample.
The evolved sample exhibits a larger discrepancy, with many stars in the CMD dwarf to subgiant overlap region classified as MS. The more evolved \texttt{seca} classes are rare in this comparison: the unconstrained sample contains two RGB and five SG-RGB classifications, while none of the stars in the main-sequence sample are assigned to either class. The same seven stars occur in the evolved sample, which contains only 236 matched stars. Notably, the two stars classified as RGB by our method are assigned to the subgiant category by \cite{GodoyRivera25}. Their giant branch category itself contains only three stars in the unconstrained and evolved samples; we classify two of these as SG and one as SG-RGB. These small numbers preclude a meaningful assessment of agreement in the giant regime. We have then a very similar classification by the two approaches for dwarfs and subgiants, and some differences in the classification of stars near the dwarf to subgiant boundary.
The method of \cite{GodoyRivera25} provides a CMD-based classification over a substantially broader stellar parameter space than the one considered in this work. The comparison should therefore be understood as an assessment of consistency within the overlapping parameter space and not as a test of the relative completeness or performance of the two methods.

Overall, these comparisons shows that our classification broadly agrees with the evolutionary loci occupied by the stellar populations in the CMD and other diagnostic diagrams, while providing a more physically motivated classification based on mass-dependent seismic boundaries.

%-------------------------------------------------------------------

\section{Validation with independent asteroseismic diagnostics}

The previous tests were only illustrative and were used to get an ensemble view of the classification method and how it compares with common methods. A direct validation can be obtained by comparison with stars characterized and classified using asteroseismology. We first tested separately our method's ability to derive the asteroseismic parameters and then to assign evolutionary stages. To do so we used three independent samples of well-characterized MS, SG, and RGB stars in our target mass range.

For the MS sample we used the stars analyzed by \citet{Moedas24}. These are asteroseismically characterized FG-type stars selected from the Kepler LEGACY and planet-host samples, excluding two planet-host stars on which the authors detected mixed modes. We identify 75 stars in the mass range $1$--$2\,M_\odot$, all with a Gaia DR3 counterpart. Eight of these lack a Gaia FLAME mass and therefore cannot be classified. 
As the study does not provide direct measurements of $\Delta\nu$ and $\nu_{\max}$ for these stars, we adopt the observed values from the LEGACY sample \citep{Huber13, SilvaAguirre17}. For the 67 matched stars, our values show systematic underestimation, with median fractional offsets of -5.89\% in $\Delta\nu$ and -10.34\% in $\nu_{\max}$, and robust scatters\footnote{Computed as $1.4826,\mathrm{MAD}$, where $\mathrm{MAD}=\mathrm{median}(|\delta_i-\tilde{\delta}|)$, $\delta_i$ is the fractional offset for each star, and $\tilde{\delta}=\mathrm{median}(\delta_i)$. The factor 1.4826 makes this estimator equivalent to the standard deviation for normally distributed data.} of 3.78\% and 6.44\%, respectively. This comparison provides a consistency check using independently determined stellar parameters, rather than a direct validation against measured seismic quantities. The comparison is shown in Fig.~\ref{fig:moedas24_seismic}.
Of the 67 stars, 59 are classified as MS, including 10 with a model-dependence warning, while 8 are classified as SG, all with a model-dependence warning. The results are summarized in Fig.~\ref{fig:moedas24_class}.

We then used the sample of 36 \textit{Kepler} SGs studied by \citet{Li20}\footnote{One of these stars, KIC199397 is one of the two subgiants mentioned in the \cite{Moedas24} paper.}. Their oscillation spectra were analyzed in detail through peak-bagging, and mixed modes were identified. The $\Delta\nu$ and $\nu_{\max}$ independently measured by the authors can therefore be directly compared with those calculated using our method. After we cross-matched the sources with Gaia DR3 within $1''$ of the original coordinates and restricted the sample to $1$--$2\,M_\odot$, 26 stars remained for the comparison. The agreement between the derived seismic quantities and those measured directly from the \textit{Kepler} oscillation spectra is excellent. The median fractional offsets are +0.13\% for $\Delta\nu$ and -1.82\% for $\nu_{\max}$, with robust scatters of 4.23\% and 5.52\%, respectively. The comparison is shown in Fig.~\ref{fig:li20_seismic}. This demonstrates that the scaling relations used, when applied to accurate Gaia-derived masses, radii and effective temperatures, reproduce the independently measured global seismic properties also with excellent accuracy.
The evolutionary classifications obtained for these stars are presented in Fig.~\ref{fig:li20_class}. Of the 26 stars, 13 are classified as SG, 1 lies in the MS--SG transition region, and the remaining 12 are classified as MS. Thus, while the seismic quantities are reproduced very accurately, the evolutionary classification shows substantial sensitivity to the location of the stars relative to the mass-dependent transition frequencies.

For the RGB regime, we used the comprehensive evolutionary-status catalog of \citet{Vrard25}, which provides RGB and red-clump (RC) classifications for approximately 19,000 \textit{Kepler} giants based on six independent asteroseismic techniques. Our method was not designed to distinguish RGB stars from core-helium-burning stars, and the standard asteroseismic scaling relations are subject to important limitations for RC stars.
We then restricted our comparison to the much smaller sample of 203 stars identified as certain RGB stars by \citet{Vrard25}. Only 12 of these lie in the $1$--$2\,M_\odot$ mass range, and all are classified as RGB, without triggering any model-dependence or parameter-uncertainty warnings. Figure~\ref{fig:vrard25_seismic} shows a comparison of the asteroseismic quantities derived with our method and those published by \cite{Vrard25}.

These comparisons are subject to two main limitations: the small number of stars that fall within our target mass range and the fact that all stars in the RGB sample carry \texttt{flags\_flame}=\texttt{10}, which indicates the reduced reliability of their Gaia FLAME parameters. Nevertheless, the tests show that our model can broadly reproduce independently established asteroseismic evolutionary classifications, with a tendency to assign a lower evolutionary stage than the reference classification. 

As an additional separate validation, we compared the seismic parameters predicted by \texttt{seca} with those reported in the APOGEE–Kepler Asteroseismic Science Consortium (APOKASC) catalog \citep{Pinsonneault25}. Starting from the 12,384 stars in the APOKASC-3 Gold and Silver samples, we cross-matched the catalog with Gaia DR3 and selected stars with \(1 < M_{\rm FLAME}/M_\odot < 2\) and valid values of the stellar parameters and seismic quantities required for the comparison; this yielded a sample of 979 stars. We further applied Gaia DR3 astrometric quality cuts (\(\varpi/\sigma_\varpi > 10\) and renormalised unit weight error (RUWE) \(<1.4\)), retaining 875 stars. Our method classifies all 979 stars as RGBs, demonstrating consistent classification across this selected sample. The comparison reveals systematic positive offsets in both \(\Delta\nu\) and \(\nu_{\max}\), which persist after filtering: the median residuals decrease only slightly, from \(+13.6\%\) to \(+13.0\%\) for \(\Delta\nu\), and from \(+21.5\%\) to \(+21.0\%\) for \(\nu_{\max}\). The robust scatter in the filtered sample remains substantial, at \(13.9\%\) and \(26.8\%\), respectively. Finally, 950 of the 979 stars have Gaia FLAME quality flags other than \texttt{00}, which indicates potential limitations in the underlying stellar-parameter estimates for much of the sample, and can be associated to the asteroseismic parameters discrepancies. 
Unlike the comparison with \cite{Vrard25}, which provides a direct assessment against an independent asteroseismic classification, the APOKASC-3 analysis should be regarded as a complementary consistency check. The heterogeneity of the sample and the scatter in the seismic quantities warrant caution when interpreting the level of agreement.

\section{The \texttt{seca} package}

We prepared a lightweight \texttt{python} package, \texttt{seca}\footnote{\url{https://github.com/pedrorfigueira/seca}} (Stellar Evolutionary Classification with Asteroseismology) to perform the classification using the method described above. The package receives stellar mass, radius, and effective temperature as inputs, or a stellar identifier to retrieve these quantities directly from \textit{Gaia} DR3 (either a Gaia DR3 source identifier or a SIMBAD identifier)\footnote{Right after acceptance of the paper Gaia DR4 was released; for an updated version of the package using this dataset check the repository.}. In this case, the package reports whether the input mass lies outside the calibrated range of $1$--$2M_\odot$, for which the classification involves extrapolation and is not recommended. It also supports catalog input for the simultaneous classification of multiple objects. In addition to the reference solar calibration, \texttt{seca} evaluates the classification obtained with alternative BaSTI models and reports cases in which they differ from the result with the reference one. The user can also select which BaSTI calibration is adopted as the reference for the classification, which allows the nominal result to be evaluated against different model assumptions. The package also propagates the \texttt{flags\_flame} information and associated quality warnings when Gaia FLAME parameters are used. When stellar-parameter uncertainties are provided, their effect on the classification is evaluated through error propagation to $\Delta\nu$ and $\nu_{\max}$; a warning is issued if varying either quantity independently within its $2\sigma$ uncertainty changes the final classification.
The package additionally flags cases in which $\Delta\nu$ classifies a star as an RGB star while $\nu_{\max}$ classifies it as an MS star, a combination that may indicate a positive offset in the input stellar mass.

%-------------------------------------------------------------------

\section{Discussion}

\subsection{Inherent limitations to our method}

When using \textit{Gaia} masses as input, it is important to remember that FLAME DR3 uses solar-metallicity BaSTI models to infer mass and age \citep{Creevey23}. \cite{CreeveyLebreton2022} showed that for metal-rich stars FLAME tends to underestimate the mass, while for metal-poor stars FLAME tends to overestimate the mass. For MS and SG stars, the metallicity-dependent effect can be corrected a posteriori using a calibration provided by the authors; for giants no correction is provided, and the authors recommend using it only for targets with [Fe/H] between -0.40 and +0.45.

The calibration adopted in this work is based on solar-metallicity evolutionary models, and the predicted transition frequencies show a measurable dependence on metallicity (Appendix A). This introduces a systematic uncertainty that is distinct from the formal uncertainties propagated from the stellar fundamental parameters. For the Gaia DR3 FLAME sample, we retain the solar-metallicity calibration because the FLAME stellar parameters themselves are derived within a model framework that assumes solar metallicity, and introducing the Gaia metallicity estimates as an additional correction would not provide a fully self-consistent treatment. The metallicity dependence should nevertheless be considered when applying \texttt{seca} to stars with independently determined stellar parameters. For this purpose, the code allows the user to inspect the classification under different metallicity assumptions, which provides a way to assess the sensitivity of the evolutionary classification to this systematic effect.

An intrinsic limitation of our method is the use of the standard asteroseismic scaling relations, which may introduce systematic biases in the inferred stellar parameters. For red giants, \cite{Gaulme16} found that the uncorrected scaling relations, as formulated by \cite{Kjeldsen95} and used in this work, overestimate stellar masses and radii by approximately 26\% and 9\%, respectively, while the application of corrections reduces these biases to approximately 15\% and 5\%. \cite{Zinn23} showed that the assumption of adiabatic oscillations contributes to the overestimation of radii in luminous giants, which highlights that the accuracy of the scaling relations depends on stellar properties and that residual systematic uncertainties remain, particularly for highly evolved stars. Consequently, the asteroseismic parameters derived with our method should be interpreted with these potential systematic uncertainties in mind.

\subsection{Observational limitations to the method's application}

Accurate stellar mass determinations are very challenging, and it has been shown they are limited at $\sim$5\% by fundamental modeling uncertainties \citep{Tayar22}. An accuracy substantially poorer than represented by the formal uncertainties will have a double negative effect on our method: it will propagate into the asteroseismic quantities in a way that is not correctly quantified, and will shift the transition frequencies, which have been calibrated as a function of stellar mass.
Using another reference dataset instead of \textit{Gaia} does not solve the problem. Large photometric (model-based) catalogs will have essentially the same fundamental difficulty: mass is inferred from \(T_{\rm eff}\), luminosity/radius, metallicity and evolutionary models, and evolved stars are particularly degenerate. Using spectroscopic masses provides no clear advantage. Independent comparisons between spectroscopic and asteroseismic masses of evolved stars have reported systematic offsets, particularly for intermediate-mass stars above approximately \(1.6\,M_\odot\) \citep{Stello17, Malla20, Malla24}. However, other benchmark studies have found no significant systematic discrepancy between evolutionary-track masses and independent mass estimates \citep{GhezziJohnson15, North17}, which suggests that the magnitude and significance of the offset depend on the sample and the adopted methods and constraints. Having no better alternative, we focus then on the limitation of our working datasets: FLAME masses from \textit{Gaia}.

\cite{Creevey23} state that FLAME masses are reliable for MS and SG, but that RGB are problematic. In particular, they found that RGB with \(M>2\,M_\odot\) are misclassified and explicitly recommend that such FLAME masses should not be used. For these stars degeneracies in the stellar models when the input uncertainties are propagated lead to FLAME masses being overestimated, with typical offsets of roughly 20–50\%, even under favorable conditions.

These difficulties prompted us to include a mass-offset diagnostic. When the two parameters yield the extreme and opposing classifications of RGB from $\Delta\nu$ and of MS from $\nu_{\mathrm{max}}$, we flag the result as indicating a possible positive offset in the adopted stellar mass. This diagnostic reflects the different mass dependencies of the two scaling relations: at fixed radius and effective temperature, an overestimated mass increases both $\Delta\nu$ and $\nu_{\mathrm{max}}$, but the corresponding transition frequencies have different mass dependences. In particular, the MS--SG and SG--RGB transition frequencies decrease with increasing mass for $\Delta\nu$, whereas they increase with mass for $\nu_{\mathrm{max}}$ over the relevant mass range. An overestimated mass can therefore shift the $\Delta\nu$ classification toward RGB while shifting the $\nu_{\mathrm{max}}$ classification toward MS. The warning does not alter the assigned evolutionary stage and does not establish that the input mass is incorrect; it highlights a potentially problematic combination of classifications that warrants caution when interpreting the result.

\vspace{0.2cm}

The method presented here and the \texttt{seca} package are therefore best used as a first step in defining a classification scheme that can subsequently be refined. A selection based on the package can motivate targeted observations that enable a more detailed characterization and more accurate classification, either by providing more accurate parameters as input to \texttt{seca} or by using alternative methods.

%-------------------------------------------------------------------

\section{Conclusions}

We presented a simple method to infer the broad evolutionary stage of a star from its fundamental stellar parameters. The method uses stellar mass, radius and effective temperature to estimate the asteroseismic quantities $\Delta\nu$ and $\nu_{\rm max}$ through standard scaling relations, and classifies the star by comparing these quantities with mass-dependent transition frequencies calibrated on stellar evolutionary tracks. The resulting classification distinguishes MS, SG, and RGB stars, while also identifying transition regions between stages.

The method is applied to \textit{Gaia} data, to stars with masses between $1$ and $2\,M_\odot$, adopting a BaSTI reference model. Comparisons with independent asteroseismic samples show that the method reproduces the global asteroseismic parameters well and broadly recovers the evolutionary sequence, while highlighting the the sensitivity of the classification near evolutionary boundaries.
The method is particularly sensitive to the accuracy of the stellar parameters, and in particular to that of the stellar mass. An inaccurate mass determination will have a twofold impact on the results: it will affect the asteroseismic quantities in a way that is not properly quantified in the error propagation, and it will shift the mass-dependent transition frequencies. We have implemented a series of safeguards in our code to identify such cases and treat them conservatively, while warning the user about this fundamental limitation of the method.

We provide a \texttt{python} package named \texttt{seca}, which automates the classification and performs quality checks for user-provided and \textit{Gaia}-derived parameters. The package reports warnings when the classification is sensitive to the adopted stellar-evolution model or to the propagated uncertainties in the stellar parameters, among others.
The primary motivation for \texttt{seca} is as a diagnostic tool for the preparation of exoplanet-search programs in which knowledge of the approximate evolutionary stage is important. However, its application is not restricted to exoplanet studies, and the method can be useful whenever a coarse evolutionary classification is informative. \texttt{seca} automates an analysis that would otherwise commonly be performed using CMD or similar diagrams, while providing an explicit and reproducible classification scheme.

Finally, \texttt{seca} is not intended to replace asteroseismic analysis. Detailed asteroseismology, particularly when individual oscillation frequencies and mixed modes are available, provides substantially more information on the internal structure and evolutionary state of a star. The purpose of \texttt{seca} is instead to provide a fast and homogeneous first-order classification from fundamental stellar parameters, enabling evolutionary information to be incorporated into large stellar samples without requiring a dedicated asteroseismic analysis for every object.

%-------------------------------------------------------------------

\begin{acknowledgements}

We thank the anonymous referee for very constructive comments that significantly improved our manuscript. PF acknowledges support from the COST Action CA22133 PLANETS. PF and RL acknowledges financial support from the Severo Ochoa grant CEX2021-001131-S funded by MCIN/AEI/10.13039/501100011033. PF is also funded by the European Union (ERC, THIRSTEE, 101164189). Views and opinions expressed are however those of the author(s) only and do not necessarily reflect those of the European Union or the European Research Council. Neither the European Union nor the granting authority can be held responsible for them.

This work has made use of data from the European Space Agency (ESA) mission {\it Gaia}, processed by the {\it Gaia} Data Processing and Analysis Consortium (DPAC). Funding for the DPAC has been provided by national institutions, in particular the institutions participating in the {\it Gaia} Multilateral Agreement.

We gratefully acknowledge the use of the \texttt{NumPy} \citep{Harris20} and \texttt{Astroquery} \citep{Ginsburg19} \texttt{python} packages.

ChatGPT (OpenAI), a non-agentic AI tool, was used to assist with English-language editing and the development and refinement of code used in this work. Its use was limited to human-directed assistance, with all AI-generated text and code reviewed, tested, and validated by the authors. The authors take full responsibility for the contents of this article, the code used, and the results presented.

\end{acknowledgements}

\bibliographystyle{aa}
\bibliography{bibliography.bib}

@ARTICLE{Kjeldsen95,
       author = {{Kjeldsen}, H. and {Bedding}, T.~R.},
        title = "{Amplitudes of stellar oscillations: the implications for asteroseismology.}",
      journal = {\aap},
         year = 1995,
        month = jan,
       volume = {293},
        pages = {87-106},
          doi = {10.48550/arXiv.astro-ph/9403015},
archivePrefix = {arXiv},
       eprint = {astro-ph/9403015},
 primaryClass = {astro-ph},
       adsurl = {https://ui.adsabs.harvard.edu/abs/1995A&A...293...87K}
}

@ARTICLE{Pietrinferni04,
       author = {{Pietrinferni}, Adriano and {Cassisi}, Santi and {Salaris}, Maurizio and {Castelli}, Fiorella},
        title = "{A Large Stellar Evolution Database for Population Synthesis Studies. I. Scaled Solar Models and Isochrones}",
      journal = {\apj},
         year = 2004,
        month = sep,
       volume = {612},
       number = {1},
        pages = {168-190},
          doi = {10.1086/422498},
archivePrefix = {arXiv},
       eprint = {astro-ph/0405193},
 primaryClass = {astro-ph},
       adsurl = {https://ui.adsabs.harvard.edu/abs/2004ApJ...612..168P}
}

@ARTICLE{Pietrinferni06,
       author = {{Pietrinferni}, Adriano and {Cassisi}, Santi and {Salaris}, Maurizio and {Castelli}, Fiorella},
        title = "{A Large Stellar Evolution Database for Population Synthesis Studies. II. Stellar Models and Isochrones for an {\ensuremath{\alpha}}-enhanced Metal Distribution}",
      journal = {\apj},
         year = 2006,
        month = may,
       volume = {642},
       number = {2},
        pages = {797-812},
          doi = {10.1086/501344},
archivePrefix = {arXiv},
       eprint = {astro-ph/0603721},
 primaryClass = {astro-ph},
       adsurl = {https://ui.adsabs.harvard.edu/abs/2006ApJ...642..797P}
}

@ARTICLE{Cunha07,
       author = {{Cunha}, M.~S. and {Aerts}, C. and {Christensen-Dalsgaard}, J. and {Baglin}, A. and {Bigot}, L. and {Brown}, T.~M. and {Catala}, C. and {Creevey}, O.~L. and {Domiciano de Souza}, A. and {Eggenberger}, P. and {Garcia}, P.~J.~V. and {Grundahl}, F. and {Kervella}, P. and {Kurtz}, D.~W. and {Mathias}, P. and {Miglio}, A. and {Monteiro}, M.~J.~P.~F.~G. and {Perrin}, G. and {Pijpers}, F.~P. and {Pourbaix}, D. and {Quirrenbach}, A. and {Rousselet-Perraut}, K. and {Teixeira}, T.~C. and {Th{\'e}venin}, F. and {Thompson}, M.~J.},
        title = "{Asteroseismology and interferometry}",
      journal = {\aapr},
         year = 2007,
        month = nov,
       volume = {14},
       number = {3-4},
        pages = {217-360},
          doi = {10.1007/s00159-007-0007-0},
archivePrefix = {arXiv},
       eprint = {0709.4613},
 primaryClass = {astro-ph},
       adsurl = {https://ui.adsabs.harvard.edu/abs/2007A&ARv..14..217C}
}

@ARTICLE{Johnson07,
       author = {{Johnson}, John Asher and {Fischer}, Debra A. and {Marcy}, Geoffrey W. and {Wright}, Jason T. and {Driscoll}, Peter and {Butler}, R. Paul and {Hekker}, Saskia and {Reffert}, Sabine and {Vogt}, Steven S.},
        title = "{Retired A Stars and Their Companions: Exoplanets Orbiting Three Intermediate-Mass Subgiants}",
      journal = {\apj},
         year = 2007,
        month = aug,
       volume = {665},
       number = {1},
        pages = {785-793},
          doi = {10.1086/519677},
archivePrefix = {arXiv},
       eprint = {0704.2455},
 primaryClass = {astro-ph},
       adsurl = {https://ui.adsabs.harvard.edu/abs/2007ApJ...665..785J}
}

@ARTICLE{Stello09,
       author = {{Stello}, D. and {Chaplin}, W.~J. and {Basu}, S. and {Elsworth}, Y. and {Bedding}, T.~R.},
        title = "{The relation between {\ensuremath{\Delta}}{\ensuremath{\nu}} and {\ensuremath{\nu}}$_{max}$ for solar-like oscillations}",
      journal = {\mnras},
         year = 2009,
        month = nov,
       volume = {400},
       number = {1},
        pages = {L80-L84},
          doi = {10.1111/j.1745-3933.2009.00767.x},
archivePrefix = {arXiv},
       eprint = {0909.5193},
 primaryClass = {astro-ph.SR},
       adsurl = {https://ui.adsabs.harvard.edu/abs/2009MNRAS.400L..80S}
}

@ARTICLE{Bedding10,
       author = {{Bedding}, T.~R. and {Huber}, D. and {Stello}, D. and {Elsworth}, Y.~P. and {Hekker}, S. and {Kallinger}, T. and {Mathur}, S. and {Mosser}, B. and {Preston}, H.~L. and {Ballot}, J. and {Barban}, C. and {Broomhall}, A.~M. and {Buzasi}, D.~L. and {Chaplin}, W.~J. and {Garc{\'\i}a}, R.~A. and {Gruberbauer}, M. and {Hale}, S.~J. and {De Ridder}, J. and {Frandsen}, S. and {Borucki}, W.~J. and {Brown}, T. and {Christensen-Dalsgaard}, J. and {Gilliland}, R.~L. and {Jenkins}, J.~M. and {Kjeldsen}, H. and {Koch}, D. and {Belkacem}, K. and {Bildsten}, L. and {Bruntt}, H. and {Campante}, T.~L. and {Deheuvels}, S. and {Derekas}, A. and {Dupret}, M.-A. and {Goupil}, M.-J. and {Hatzes}, A. and {Houdek}, G. and {Ireland}, M.~J. and {Jiang}, C. and {Karoff}, C. and {Kiss}, L.~L. and {Lebreton}, Y. and {Miglio}, A. and {Montalb{\'a}n}, J. and {Noels}, A. and {Roxburgh}, I.~W. and {Sangaralingam}, V. and {Stevens}, I.~R. and {Suran}, M.~D. and {Tarrant}, N.~J. and {Weiss}, A.},
        title = "{Solar-like Oscillations in Low-luminosity Red Giants: First Results from Kepler}",
      journal = {\apjl},
         year = 2010,
        month = apr,
       volume = {713},
       number = {2},
        pages = {L176-L181},
          doi = {10.1088/2041-8205/713/2/L176},
archivePrefix = {arXiv},
       eprint = {1001.0229},
 primaryClass = {astro-ph.SR},
       adsurl = {https://ui.adsabs.harvard.edu/abs/2010ApJ...713L.176B}
}

@ARTICLE{Huber11,
       author = {{Huber}, D. and {Bedding}, T.~R. and {Stello}, D. and {Hekker}, S. and {Mathur}, S. and {Mosser}, B. and {Verner}, G.~A. and {Bonanno}, A. and {Buzasi}, D.~L. and {Campante}, T.~L. and {Elsworth}, Y.~P. and {Hale}, S.~J. and {Kallinger}, T. and {Silva Aguirre}, V. and {Chaplin}, W.~J. and {De Ridder}, J. and {Garc{\'\i}a}, R.~A. and {Appourchaux}, T. and {Frandsen}, S. and {Houdek}, G. and {Molenda-{\.Z}akowicz}, J. and {Monteiro}, M.~J.~P.~F.~G. and {Christensen-Dalsgaard}, J. and {Gilliland}, R.~L. and {Kawaler}, S.~D. and {Kjeldsen}, H. and {Broomhall}, A.~M. and {Corsaro}, E. and {Salabert}, D. and {Sanderfer}, D.~T. and {Seader}, S.~E. and {Smith}, J.~C.},
        title = "{Testing Scaling Relations for Solar-like Oscillations from the Main Sequence to Red Giants Using Kepler Data}",
      journal = {\apj},
         year = 2011,
        month = dec,
       volume = {743},
       number = {2},
          eid = {143},
        pages = {143},
          doi = {10.1088/0004-637X/743/2/143},
archivePrefix = {arXiv},
       eprint = {1109.3460},
 primaryClass = {astro-ph.SR},
       adsurl = {https://ui.adsabs.harvard.edu/abs/2011ApJ...743..143H}
}

@ARTICLE{Mosser12,
       author = {{Mosser}, B. and {Elsworth}, Y. and {Hekker}, S. and {Huber}, D. and {Kallinger}, T. and {Mathur}, S. and {Belkacem}, K. and {Goupil}, M.~J. and {Samadi}, R. and {Barban}, C. and {Bedding}, T.~R. and {Chaplin}, W.~J. and {Garc{\'\i}a}, R.~A. and {Stello}, D. and {De Ridder}, J. and {Middour}, C.~K. and {Morris}, R.~L. and {Quintana}, E.~V.},
        title = "{Characterization of the power excess of solar-like oscillations in red giants with Kepler}",
      journal = {\aap},
         year = 2012,
        month = jan,
       volume = {537},
          eid = {A30},
        pages = {A30},
          doi = {10.1051/0004-6361/20111735210.1086/141952},
archivePrefix = {arXiv},
       eprint = {1110.0980},
 primaryClass = {astro-ph.SR},
       adsurl = {https://ui.adsabs.harvard.edu/abs/2012A&A...537A..30M}
}

@ARTICLE{Chaplin13,
       author = {{Chaplin}, William J. and {Miglio}, Andrea},
        title = "{Asteroseismology of Solar-Type and Red-Giant Stars}",
      journal = {\araa},
         year = 2013,
        month = aug,
       volume = {51},
       number = {1},
        pages = {353-392},
          doi = {10.1146/annurev-astro-082812-140938},
archivePrefix = {arXiv},
       eprint = {1303.1957},
 primaryClass = {astro-ph.SR},
       adsurl = {https://ui.adsabs.harvard.edu/abs/2013ARA&A..51..353C}
}

@ARTICLE{Huber13,
       author = {{Huber}, Daniel and {Chaplin}, William J. and {Christensen-Dalsgaard}, J{\o}rgen and {Gilliland}, Ronald L. and {Kjeldsen}, Hans and {Buchhave}, Lars A. and {Fischer}, Debra A. and {Lissauer}, Jack J. and {Rowe}, Jason F. and {Sanchis-Ojeda}, Roberto and {Basu}, Sarbani and {Handberg}, Rasmus and {Hekker}, Saskia and {Howard}, Andrew W. and {Isaacson}, Howard and {Karoff}, Christoffer and {Latham}, David W. and {Lund}, Mikkel N. and {Lundkvist}, Mia and {Marcy}, Geoffrey W. and {Miglio}, Andrea and {Silva Aguirre}, Victor and {Stello}, Dennis and {Arentoft}, Torben and {Barclay}, Thomas and {Bedding}, Timothy R. and {Burke}, Christopher J. and {Christiansen}, Jessie L. and {Elsworth}, Yvonne P. and {Haas}, Michael R. and {Kawaler}, Steven D. and {Metcalfe}, Travis S. and {Mullally}, Fergal and {Thompson}, Susan E.},
        title = "{Fundamental Properties of Kepler Planet-candidate Host Stars using Asteroseismology}",
      journal = {\apj},
         year = 2013,
        month = apr,
       volume = {767},
       number = {2},
          eid = {127},
        pages = {127},
          doi = {10.1088/0004-637X/767/2/127},
archivePrefix = {arXiv},
       eprint = {1302.2624},
 primaryClass = {astro-ph.SR},
       adsurl = {https://ui.adsabs.harvard.edu/abs/2013ApJ...767..127H}
}

@ARTICLE{Mosser14,
       author = {{Mosser}, B. and {Benomar}, O. and {Belkacem}, K. and {Goupil}, M.~J. and {Lagarde}, N. and {Michel}, E. and {Lebreton}, Y. and {Stello}, D. and {Vrard}, M. and {Barban}, C. and {Bedding}, T.~R. and {Deheuvels}, S. and {Chaplin}, W.~J. and {De Ridder}, J. and {Elsworth}, Y. and {Montalban}, J. and {Noels}, A. and {Ouazzani}, R.~M. and {Samadi}, R. and {White}, T.~R. and {Kjeldsen}, H.},
        title = "{Mixed modes in red giants: a window on stellar evolution}",
      journal = {\aap},
         year = 2014,
        month = dec,
       volume = {572},
          eid = {L5},
        pages = {L5},
          doi = {10.1051/0004-6361/201425039},
archivePrefix = {arXiv},
       eprint = {1411.1082},
 primaryClass = {astro-ph.SR},
       adsurl = {https://ui.adsabs.harvard.edu/abs/2014A&A...572L...5M}
}

@ARTICLE{GhezziJohnson15,
       author = {{Ghezzi}, Luan and {Johnson}, John Asher},
        title = "{Beyond the Main Sequence: Testing the Accuracy of Stellar Masses Predicted by the PARSEC Evolutionary Tracks}",
      journal = {\apj},
         year = 2015,
        month = oct,
       volume = {812},
       number = {2},
          eid = {96},
        pages = {96},
          doi = {10.1088/0004-637X/812/2/96},
archivePrefix = {arXiv},
       eprint = {1508.01254},
 primaryClass = {astro-ph.SR},
       adsurl = {https://ui.adsabs.harvard.edu/abs/2015ApJ...812...96G}
}

@ARTICLE{Choi16,
       author = {{Choi}, Jieun and {Dotter}, Aaron and {Conroy}, Charlie and {Cantiello}, Matteo and {Paxton}, Bill and {Johnson}, Benjamin D.},
        title = "{Mesa Isochrones and Stellar Tracks (MIST). I. Solar-scaled Models}",
      journal = {\apj},
         year = 2016,
        month = jun,
       volume = {823},
       number = {2},
          eid = {102},
        pages = {102},
          doi = {10.3847/0004-637X/823/2/102},
archivePrefix = {arXiv},
       eprint = {1604.08592},
 primaryClass = {astro-ph.SR},
       adsurl = {https://ui.adsabs.harvard.edu/abs/2016ApJ...823..102C}
}

@ARTICLE{Dotter16,
       author = {{Dotter}, Aaron},
        title = "{MESA Isochrones and Stellar Tracks (MIST) 0: Methods for the Construction of Stellar Isochrones}",
      journal = {\apjs},
         year = 2016,
        month = jan,
       volume = {222},
       number = {1},
          eid = {8},
        pages = {8},
          doi = {10.3847/0067-0049/222/1/8},
archivePrefix = {arXiv},
       eprint = {1601.05144},
 primaryClass = {astro-ph.SR},
       adsurl = {https://ui.adsabs.harvard.edu/abs/2016ApJS..222....8D}
}

@ARTICLE{GaiaCollaboration16,
       author = {{Gaia Collaboration} and {Prusti}, T. and {de Bruijne}, J.~H.~J. and {Brown}, A.~G.~A. and {Vallenari}, A. and {Babusiaux}, C. and {Bailer-Jones}, C.~A.~L. and {Bastian}, U. and {Biermann}, M. and {Evans}, D.~W. and {Eyer}, L. and {Jansen}, F. and {Jordi}, C. and {Klioner}, S.~A. and {Lammers}, U. and {Lindegren}, L. and {Luri}, X. and {Mignard}, F. and {Milligan}, D.~J. and {Panem}, C. and {Poinsignon}, V. and {Pourbaix}, D. and {Randich}, S. and {Sarri}, G. and {Sartoretti}, P. and {Siddiqui}, H.~I. and {Soubiran}, C. and {Valette}, V. and {van Leeuwen}, F. and {Walton}, N.~A. and {Aerts}, C. and {Arenou}, F. and {Cropper}, M. and {Drimmel}, R. and {H{\o}g}, E. and {Katz}, D. and {Lattanzi}, M.~G. and {O'Mullane}, W. and {Grebel}, E.~K. and {Holland}, A.~D. and {Huc}, C. and {Passot}, X. and {Bramante}, L. and {Cacciari}, C. and {Casta{\~n}eda}, J. and {Chaoul}, L. and {Cheek}, N. and {De Angeli}, F. and {Fabricius}, C. and {Guerra}, R. and {Hern{\'a}ndez}, J. and {Jean-Antoine-Piccolo}, A. and {Masana}, E. and {Messineo}, R. and {Mowlavi}, N. and {Nienartowicz}, K. and {Ord{\'o}{\~n}ez-Blanco}, D. and {Panuzzo}, P. and {Portell}, J. and {Richards}, P.~J. and {Riello}, M. and {Seabroke}, G.~M. and {Tanga}, P. and {Th{\'e}venin}, F. and {Torra}, J. and {Els}, S.~G. and {Gracia-Abril}, G. and {Comoretto}, G. and {Garcia-Reinaldos}, M. and {Lock}, T. and {Mercier}, E. and {Altmann}, M. and {Andrae}, R. and {Astraatmadja}, T.~L. and {Bellas-Velidis}, I. and {Benson}, K. and {Berthier}, J. and {Blomme}, R. and {Busso}, G. and {Carry}, B. and {Cellino}, A. and {Clementini}, G. and {Cowell}, S. and {Creevey}, O. and {Cuypers}, J. and {Davidson}, M. and {De Ridder}, J. and {de Torres}, A. and {Delchambre}, L. and {Dell'Oro}, A. and {Ducourant}, C. and {Fr{\'e}mat}, Y. and {Garc{\'\i}a-Torres}, M. and {Gosset}, E. and {Halbwachs}, J.-L. and {Hambly}, N.~C. and {Harrison}, D.~L. and {Hauser}, M. and {Hestroffer}, D. and {Hodgkin}, S.~T. and {Huckle}, H.~E. and {Hutton}, A. and {Jasniewicz}, G. and {Jordan}, S. and {Kontizas}, M. and {Korn}, A.~J. and {Lanzafame}, A.~C. and {Manteiga}, M. and {Moitinho}, A. and {Muinonen}, K. and {Osinde}, J. and {Pancino}, E. and {Pauwels}, T. and {Petit}, J.-M. and {Recio-Blanco}, A. and {Robin}, A.~C. and {Sarro}, L.~M. and {Siopis}, C. and {Smith}, M. and {Smith}, K.~W. and {Sozzetti}, A. and {Thuillot}, W. and {van Reeven}, W. and {Viala}, Y. and {Abbas}, U. and {Abreu Aramburu}, A. and {Accart}, S. and {Aguado}, J.~J. and {Allan}, P.~M. and {Allasia}, W. and {Altavilla}, G. and {{\'A}lvarez}, M.~A. and {Alves}, J. and {Anderson}, R.~I. and {Andrei}, A.~H. and {Anglada Varela}, E. and {Antiche}, E. and {Antoja}, T. and {Ant{\'o}n}, S. and {Arcay}, B. and {Atzei}, A. and {Ayache}, L. and {Bach}, N. and {Baker}, S.~G. and {Balaguer-N{\'u}{\~n}ez}, L. and {Barache}, C. and {Barata}, C. and {Barbier}, A. and {Barblan}, F. and {Baroni}, M. and {Barrado y Navascu{\'e}s}, D. and {Barros}, M. and {Barstow}, M.~A. and {Becciani}, U. and {Bellazzini}, M. and {Bellei}, G. and {Bello Garc{\'\i}a}, A. and {Belokurov}, V. and {Bendjoya}, P. and {Berihuete}, A. and {Bianchi}, L. and {Bienaym{\'e}}, O. and {Billebaud}, F. and {Blagorodnova}, N. and {Blanco-Cuaresma}, S. and {Boch}, T. and {Bombrun}, A. and {Borrachero}, R. and {Bouquillon}, S. and {Bourda}, G. and {Bouy}, H. and {Bragaglia}, A. and {Breddels}, M.~A. and {Brouillet}, N. and {Br{\"u}semeister}, T. and {Bucciarelli}, B. and {Budnik}, F. and {Burgess}, P. and {Burgon}, R. and {Burlacu}, A. and {Busonero}, D. and {Buzzi}, R. and {Caffau}, E. and {Cambras}, J. and {Campbell}, H. and {Cancelliere}, R. and {Cantat-Gaudin}, T. and {Carlucci}, T. and {Carrasco}, J.~M. and {Castellani}, M. and {Charlot}, P. and {Charnas}, J. and {Charvet}, P. and {Chassat}, F. and {Chiavassa}, A. and {Clotet}, M. and {Cocozza}, G. and {Collins}, R.~S. and {Collins}, P. and {Costigan}, G.},
        title = "{The Gaia mission}",
      journal = {\aap},
         year = 2016,
        month = nov,
       volume = {595},
          eid = {A1},
        pages = {A1},
          doi = {10.1051/0004-6361/201629272},
archivePrefix = {arXiv},
       eprint = {1609.04153},
 primaryClass = {astro-ph.IM},
       adsurl = {https://ui.adsabs.harvard.edu/abs/2016A&A...595A...1G}
}

@ARTICLE{Gaulme16,
       author = {{Gaulme}, P. and {McKeever}, J. and {Jackiewicz}, J. and {Rawls}, M.~L. and {Corsaro}, E. and {Mosser}, B. and {Southworth}, J. and {Mahadevan}, S. and {Bender}, C. and {Deshpande}, R.},
        title = "{Testing the Asteroseismic Scaling Relations for Red Giants with Eclipsing Binaries Observed by Kepler}",
      journal = {\apj},
         year = 2016,
        month = dec,
       volume = {832},
       number = {2},
          eid = {121},
        pages = {121},
          doi = {10.3847/0004-637X/832/2/121},
archivePrefix = {arXiv},
       eprint = {1609.06645},
 primaryClass = {astro-ph.SR},
       adsurl = {https://ui.adsabs.harvard.edu/abs/2016ApJ...832..121G}
}

@ARTICLE{North17,
       author = {{North}, Thomas S.~H. and {Campante}, Tiago L. and {Miglio}, Andxsrea and {Davies}, Guy R. and {Grunblatt}, Samuel K. and {Huber}, Daniel and {Kuszlewicz}, James S. and {Lund}, Mikkel N. and {Cooke}, Benjamin F. and {Chaplin}, William J.},
        title = "{The masses of retired A stars with asteroseismology: Kepler and K2 observations of exoplanet hosts}",
      journal = {\mnras},
         year = 2017,
        month = dec,
       volume = {472},
       number = {2},
        pages = {1866-1878},
          doi = {10.1093/mnras/stx2009},
archivePrefix = {arXiv},
       eprint = {1708.00716},
 primaryClass = {astro-ph.SR},
       adsurl = {https://ui.adsabs.harvard.edu/abs/2017MNRAS.472.1866N}
}

@ARTICLE{SilvaAguirre17,
       author = {{Silva Aguirre}, V{\'\i}ctor and {Lund}, Mikkel N. and {Antia}, H.~M. and {Ball}, Warrick H. and {Basu}, Sarbani and {Christensen-Dalsgaard}, J{\o}rgen and {Lebreton}, Yveline and {Reese}, Daniel R. and {Verma}, Kuldeep and {Casagrande}, Luca and {Justesen}, Anders B. and {Mosumgaard}, Jakob R. and {Chaplin}, William J. and {Bedding}, Timothy R. and {Davies}, Guy R. and {Handberg}, Rasmus and {Houdek}, G{\"u}nter and {Huber}, Daniel and {Kjeldsen}, Hans and {Latham}, David W. and {White}, Timothy R. and {Coelho}, Hugo R. and {Miglio}, Andrea and {Rendle}, Ben},
        title = "{Standing on the Shoulders of Dwarfs: the Kepler Asteroseismic LEGACY Sample. II.Radii, Masses, and Ages}",
      journal = {\apj},
         year = 2017,
        month = feb,
       volume = {835},
       number = {2},
          eid = {173},
        pages = {173},
          doi = {10.3847/1538-4357/835/2/173},
archivePrefix = {arXiv},
       eprint = {1611.08776},
 primaryClass = {astro-ph.SR},
       adsurl = {https://ui.adsabs.harvard.edu/abs/2017ApJ...835..173S}
}

@ARTICLE{Stello17,
       author = {{Stello}, Dennis and {Huber}, Daniel and {Grundahl}, Frank and {Lloyd}, James and {Ireland}, Mike and {Casagrande}, Luca and {Fredslund}, Mads and {Bedding}, Timothy R. and {Palle}, Pere L. and {Antoci}, Victoria and {Kjeldsen}, Hans and {Christensen-Dalsgaard}, J{\o}rgen},
        title = "{Asteroseismic masses of retired planet-hosting A-stars using SONG}",
      journal = {\mnras},
         year = 2017,
        month = dec,
       volume = {472},
       number = {4},
        pages = {4110-4116},
          doi = {10.1093/mnras/stx2295},
archivePrefix = {arXiv},
       eprint = {1708.09613},
 primaryClass = {astro-ph.EP},
       adsurl = {https://ui.adsabs.harvard.edu/abs/2017MNRAS.472.4110S}
}

@ARTICLE{Hidalgo18,
       author = {{Hidalgo}, Sebastian L. and {Pietrinferni}, Adriano and {Cassisi}, Santi and {Salaris}, Maurizio and {Mucciarelli}, Alessio and {Savino}, Alessandro and {Aparicio}, Antonio and {Silva Aguirre}, Victor and {Verma}, Kuldeep},
        title = "{The Updated BaSTI Stellar Evolution Models and Isochrones. I. Solar-scaled Calculations}",
      journal = {\apj},
         year = 2018,
        month = apr,
       volume = {856},
       number = {2},
          eid = {125},
        pages = {125},
          doi = {10.3847/1538-4357/aab158},
archivePrefix = {arXiv},
       eprint = {1802.07319},
 primaryClass = {astro-ph.GA},
       adsurl = {https://ui.adsabs.harvard.edu/abs/2018ApJ...856..125H}
}

@ARTICLE{GaiaCollaboration18,
       author = {{Gaia Collaboration} and {Babusiaux}, C. and {van Leeuwen}, F. and {Barstow}, M.~A. and {Jordi}, C. and {Vallenari}, A. and {Bossini}, D. and {Bressan}, A. and {Cantat-Gaudin}, T. and {van Leeuwen}, M. and {Brown}, A.~G.~A. and {Prusti}, T. and {de Bruijne}, J.~H.~J. and {Bailer-Jones}, C.~A.~L. and {Biermann}, M. and {Evans}, D.~W. and {Eyer}, L. and {Jansen}, F. and {Klioner}, S.~A. and {Lammers}, U. and {Lindegren}, L. and {Luri}, X. and {Mignard}, F. and {Panem}, C. and {Pourbaix}, D. and {Randich}, S. and {Sartoretti}, P. and {Siddiqui}, H.~I. and {Soubiran}, C. and {Walton}, N.~A. and {Arenou}, F. and {Bastian}, U. and {Cropper}, M. and {Drimmel}, R. and {Katz}, D. and {Lattanzi}, M.~G. and {Bakker}, J. and {Cacciari}, C. and {Casta{\~n}eda}, J. and {Chaoul}, L. and {Cheek}, N. and {De Angeli}, F. and {Fabricius}, C. and {Guerra}, R. and {Holl}, B. and {Masana}, E. and {Messineo}, R. and {Mowlavi}, N. and {Nienartowicz}, K. and {Panuzzo}, P. and {Portell}, J. and {Riello}, M. and {Seabroke}, G.~M. and {Tanga}, P. and {Th{\'e}venin}, F. and {Gracia-Abril}, G. and {Comoretto}, G. and {Garcia-Reinaldos}, M. and {Teyssier}, D. and {Altmann}, M. and {Andrae}, R. and {Audard}, M. and {Bellas-Velidis}, I. and {Benson}, K. and {Berthier}, J. and {Blomme}, R. and {Burgess}, P. and {Busso}, G. and {Carry}, B. and {Cellino}, A. and {Clementini}, G. and {Clotet}, M. and {Creevey}, O. and {Davidson}, M. and {De Ridder}, J. and {Delchambre}, L. and {Dell'Oro}, A. and {Ducourant}, C. and {Fern{\'a}ndez-Hern{\'a}ndez}, J. and {Fouesneau}, M. and {Fr{\'e}mat}, Y. and {Galluccio}, L. and {Garc{\'\i}a-Torres}, M. and {Gonz{\'a}lez-N{\'u}{\~n}ez}, J. and {Gonz{\'a}lez-Vidal}, J.~J. and {Gosset}, E. and {Guy}, L.~P. and {Halbwachs}, J.-L. and {Hambly}, N.~C. and {Harrison}, D.~L. and {Hern{\'a}ndez}, J. and {Hestroffer}, D. and {Hodgkin}, S.~T. and {Hutton}, A. and {Jasniewicz}, G. and {Jean-Antoine-Piccolo}, A. and {Jordan}, S. and {Korn}, A.~J. and {Krone-Martins}, A. and {Lanzafame}, A.~C. and {Lebzelter}, T. and {L{\"o}ffler}, W. and {Manteiga}, M. and {Marrese}, P.~M. and {Mart{\'\i}n-Fleitas}, J.~M. and {Moitinho}, A. and {Mora}, A. and {Muinonen}, K. and {Osinde}, J. and {Pancino}, E. and {Pauwels}, T. and {Petit}, J.-M. and {Recio-Blanco}, A. and {Richards}, P.~J. and {Rimoldini}, L. and {Robin}, A.~C. and {Sarro}, L.~M. and {Siopis}, C. and {Smith}, M. and {Sozzetti}, A. and {S{\"u}veges}, M. and {Torra}, J. and {van Reeven}, W. and {Abbas}, U. and {Abreu Aramburu}, A. and {Accart}, S. and {Aerts}, C. and {Altavilla}, G. and {{\'A}lvarez}, M.~A. and {Alvarez}, R. and {Alves}, J. and {Anderson}, R.~I. and {Andrei}, A.~H. and {Anglada Varela}, E. and {Antiche}, E. and {Antoja}, T. and {Arcay}, B. and {Astraatmadja}, T.~L. and {Bach}, N. and {Baker}, S.~G. and {Balaguer-N{\'u}{\~n}ez}, L. and {Balm}, P. and {Barache}, C. and {Barata}, C. and {Barbato}, D. and {Barblan}, F. and {Barklem}, P.~S. and {Barrado}, D. and {Barros}, M. and {Bartholom{\'e} Mu{\~n}oz}, L. and {Bassilana}, J.-L. and {Becciani}, U. and {Bellazzini}, M. and {Berihuete}, A. and {Bertone}, S. and {Bianchi}, L. and {Bienaym{\'e}}, O. and {Blanco-Cuaresma}, S. and {Boch}, T. and {Boeche}, C. and {Bombrun}, A. and {Borrachero}, R. and {Bouquillon}, S. and {Bourda}, G. and {Bragaglia}, A. and {Bramante}, L. and {Breddels}, M.~A. and {Brouillet}, N. and {Br{\"u}semeister}, T. and {Brugaletta}, E. and {Bucciarelli}, B. and {Burlacu}, A. and {Busonero}, D. and {Butkevich}, A.~G. and {Buzzi}, R. and {Caffau}, E. and {Cancelliere}, R. and {Cannizzaro}, G. and {Carballo}, R. and {Carlucci}, T. and {Carrasco}, J.~M. and {Casamiquela}, L. and {Castellani}, M. and {Castro-Ginard}, A. and {Charlot}, P. and {Chemin}, L. and {Chiavassa}, A. and {Cocozza}, G. and {Costigan}, G. and {Cowell}, S. and {Crifo}, F. and {Crosta}, M. and {Crowley}, C. and {Cuypers}, J. and {Dafonte}, C. and {Damerdji}, Y. and {Dapergolas}, A. and {David}, P. and {David}, M. and {de Laverny}, P.},
        title = "{Gaia Data Release 2. Observational Hertzsprung-Russell diagrams}",
      journal = {\aap},
         year = 2018,
        month = aug,
       volume = {616},
          eid = {A10},
        pages = {A10},
          doi = {10.1051/0004-6361/201832843},
archivePrefix = {arXiv},
       eprint = {1804.09378},
 primaryClass = {astro-ph.SR},
       adsurl = {https://ui.adsabs.harvard.edu/abs/2018A&A...616A..10G}
}

@ARTICLE{Yu18,
       author = {{Yu}, Jie and {Huber}, Daniel and {Bedding}, Timothy R. and {Stello}, Dennis},
        title = "{Predicting radial-velocity jitter induced by stellar oscillations based on Kepler data}",
      journal = {\mnras},
         year = 2018,
        month = oct,
       volume = {480},
       number = {1},
        pages = {L48-L53},
          doi = {10.1093/mnrasl/sly123},
archivePrefix = {arXiv},
       eprint = {1807.00096},
 primaryClass = {astro-ph.EP},
       adsurl = {https://ui.adsabs.harvard.edu/abs/2018MNRAS.480L..48Y}
}

@ARTICLE{GarciaBallot19,
       author = {{Garc{\'\i}a}, Rafael A. and {Ballot}, J{\'e}r{\^o}me},
        title = "{Asteroseismology of solar-type stars}",
      journal = {Living Reviews in Solar Physics},
         year = 2019,
        month = dec,
       volume = {16},
       number = {1},
          eid = {4},
        pages = {4},
          doi = {10.1007/s41116-019-0020-1},
archivePrefix = {arXiv},
       eprint = {1906.12262},
 primaryClass = {astro-ph.SR},
       adsurl = {https://ui.adsabs.harvard.edu/abs/2019LRSP...16....4G}
}

@ARTICLE{Ginsburg19,
       author = {{Ginsburg}, Adam and {Sip{\H{o}}cz}, Brigitta M. and {Brasseur}, C.~E. and {Cowperthwaite}, Philip S. and {Craig}, Matthew W. and {Deil}, Christoph and {Guillochon}, James and {Guzman}, Giannina and {Liedtke}, Simon and {Lian Lim}, Pey and {Lockhart}, Kelly E. and {Mommert}, Michael and {Morris}, Brett M. and {Norman}, Henrik and {Parikh}, Madhura and {Persson}, Magnus V. and {Robitaille}, Thomas P. and {Segovia}, Juan-Carlos and {Singer}, Leo P. and {Tollerud}, Erik J. and {de Val-Borro}, Miguel and {Valtchanov}, Ivan and {Woillez}, Julien and {Astroquery Collaboration} and {a subset of astropy Collaboration}},
        title = "{astroquery: An Astronomical Web-querying Package in Python}",
      journal = {\aj},
         year = 2019,
        month = mar,
       volume = {157},
       number = {3},
          eid = {98},
        pages = {98},
          doi = {10.3847/1538-3881/aafc33},
archivePrefix = {arXiv},
       eprint = {1901.04520},
 primaryClass = {astro-ph.IM},
       adsurl = {https://ui.adsabs.harvard.edu/abs/2019AJ....157...98G}
}

@ARTICLE{Harris20,
       author = {{Harris}, Charles R. and {Millman}, K. Jarrod and {van der Walt}, St{\'e}fan J. and {Gommers}, Ralf and {Virtanen}, Pauli and {Cournapeau}, David and {Wieser}, Eric and {Taylor}, Julian and {Berg}, Sebastian and {Smith}, Nathaniel J. and {Kern}, Robert and {Picus}, Matti and {Hoyer}, Stephan and {van Kerkwijk}, Marten H. and {Brett}, Matthew and {Haldane}, Allan and {del R{\'\i}o}, Jaime Fern{\'a}ndez and {Wiebe}, Mark and {Peterson}, Pearu and {G{\'e}rard-Marchant}, Pierre and {Sheppard}, Kevin and {Reddy}, Tyler and {Weckesser}, Warren and {Abbasi}, Hameer and {Gohlke}, Christoph and {Oliphant}, Travis E.},
        title = "{Array programming with NumPy}",
      journal = {\nat},
         year = 2020,
        month = sep,
       volume = {585},
       number = {7825},
        pages = {357-362},
          doi = {10.1038/s41586-020-2649-2},
archivePrefix = {arXiv},
       eprint = {2006.10256},
 primaryClass = {cs.MS},
       adsurl = {https://ui.adsabs.harvard.edu/abs/2020Natur.585..357H}
}

@ARTICLE{Howe20,
       author = {{Howe}, Rachel and {Chaplin}, William J. and {Basu}, Sarbani and {Ball}, Warrick H. and {Davies}, Guy R. and {Elsworth}, Yvonne and {Hale}, Steven J. and {Miglio}, Andrea and {Nielsen}, Martin Bo and {Viani}, Lucas S.},
        title = "{Solar cycle variation of {\ensuremath{\nu}}$_{max}$ in helioseismic data and its implications for asteroseismology}",
      journal = {\mnras},
         year = 2020,
        month = mar,
       volume = {493},
       number = {1},
        pages = {L49-L53},
          doi = {10.1093/mnrasl/slaa006},
archivePrefix = {arXiv},
       eprint = {2001.10949},
 primaryClass = {astro-ph.SR},
       adsurl = {https://ui.adsabs.harvard.edu/abs/2020MNRAS.493L..49H}
}

@ARTICLE{Li20,
       author = {{Li}, Yaguang and {Bedding}, Timothy R. and {Li}, Tanda and {Bi}, Shaolan and {Stello}, Dennis and {Zhou}, Yixiao and {White}, Timothy R.},
        title = "{Asteroseismology of 36 Kepler subgiants - I. Oscillation frequencies, linewidths, and amplitudes}",
      journal = {\mnras},
         year = 2020,
        month = jun,
       volume = {495},
       number = {2},
        pages = {2363-2386},
          doi = {10.1093/mnras/staa1335},
archivePrefix = {arXiv},
       eprint = {2005.06460},
 primaryClass = {astro-ph.SR},
       adsurl = {https://ui.adsabs.harvard.edu/abs/2020MNRAS.495.2363L}
}

@ARTICLE{Luhn20,
       author = {{Luhn}, Jacob K. and {Wright}, Jason T. and {Howard}, Andrew W. and {Isaacson}, Howard},
        title = "{Astrophysical Insights into Radial Velocity Jitter from an Analysis of 600 Planet-search Stars}",
      journal = {\aj},
         year = 2020,
        month = may,
       volume = {159},
       number = {5},
          eid = {235},
        pages = {235},
          doi = {10.3847/1538-3881/ab855a},
archivePrefix = {arXiv},
       eprint = {2004.13734},
 primaryClass = {astro-ph.EP},
       adsurl = {https://ui.adsabs.harvard.edu/abs/2020AJ....159..235L}
}

@ARTICLE{Malla20,
       author = {{Malla}, Sai Prathyusha and {Stello}, Dennis and {Huber}, Daniel and {Montet}, Benjamin T. and {Bedding}, Timothy R. and {Fredslund Andersen}, Mads and {Grundahl}, Frank and {Jessen-Hansen}, Jens and {Hey}, Daniel R. and {Palle}, Pere L. and {Deng}, Licai and {Zhang}, Chunguang and {Chen}, Xiaodian and {Lloyd}, James and {Antoci}, Victoria},
        title = "{Asteroseismic masses of four evolved planet-hosting stars using SONG and TESS: resolving the retired A-star mass controversy}",
      journal = {\mnras},
         year = 2020,
        month = aug,
       volume = {496},
       number = {4},
        pages = {5423-5435},
          doi = {10.1093/mnras/staa1793},
archivePrefix = {arXiv},
       eprint = {2006.07649},
 primaryClass = {astro-ph.SR},
       adsurl = {https://ui.adsabs.harvard.edu/abs/2020MNRAS.496.5423M}
}

@ARTICLE{DalTio21,
       author = {{Dal Tio}, Piero and {Mazzi}, Alessandro and {Girardi}, L{\'e}o and {Barbieri}, Mauro and {Zaggia}, Simone and {Bressan}, Alessandro and {Chen}, Yang and {Costa}, Guglielmo and {Marigo}, Paola},
        title = "{Dissecting the Gaia HR diagram within 200 pc}",
      journal = {\mnras},
         year = 2021,
        month = oct,
       volume = {506},
       number = {4},
        pages = {5681-5697},
          doi = {10.1093/mnras/stab1964},
archivePrefix = {arXiv},
       eprint = {2107.01844},
 primaryClass = {astro-ph.SR},
       adsurl = {https://ui.adsabs.harvard.edu/abs/2021MNRAS.506.5681D}
}

@techreport{CreeveyLebreton2022,
  author      = {Creevey, Orlagh L. and Lebreton, Yveline},
  title       = {Mass and Age from {FLAME} in {Gaia} {DR3}:
                 comparison with an external code and
                 quantification of a solar-metallicity assumption},
  institution = {{Gaia} {DPAC}, Coordination Unit 8},
  number      = {GAIA-C8-TN-OCA-OLC-036},
  year        = {2022},
  month       = nov,
  url         = {https://dms.cosmos.esa.int/COSMOS/doc_fetch.php?id=1612899}
}

@ARTICLE{Tayar22,
       author = {{Tayar}, Jamie and {Claytor}, Zachary R. and {Huber}, Daniel and {van Saders}, Jennifer},
        title = "{A Guide to Realistic Uncertainties on the Fundamental Properties of Solar-type Exoplanet Host Stars}",
      journal = {\apj},
         year = 2022,
        month = mar,
       volume = {927},
       number = {1},
          eid = {31},
        pages = {31},
          doi = {10.3847/1538-4357/ac4bbc},
archivePrefix = {arXiv},
       eprint = {2012.07957},
 primaryClass = {astro-ph.EP},
       adsurl = {https://ui.adsabs.harvard.edu/abs/2022ApJ...927...31T}
}

@ARTICLE{Wolthoff22,
       author = {{Wolthoff}, Vera and {Reffert}, Sabine and {Quirrenbach}, Andreas and {Jones}, Mat{\'\i}as I. and {Wittenmyer}, Robert A. and {Jenkins}, James S.},
        title = "{Precise radial velocities of giant stars. XVI. Planet occurrence rates from the combined analysis of the Lick, EXPRESS, and PPPS giant star surveys}",
      journal = {\aap},
         year = 2022,
        month = may,
       volume = {661},
          eid = {A63},
        pages = {A63},
          doi = {10.1051/0004-6361/202142501},
archivePrefix = {arXiv},
       eprint = {2202.12800},
 primaryClass = {astro-ph.EP},
       adsurl = {https://ui.adsabs.harvard.edu/abs/2022A&A...661A..63W}
}

@ARTICLE{Creevey23,
       author = {{Creevey}, O.~L. and {Sordo}, R. and {Pailler}, F. and {Fr{\'e}mat}, Y. and {Heiter}, U. and {Th{\'e}venin}, F. and {Andrae}, R. and {Fouesneau}, M. and {Lobel}, A. and {Bailer-Jones}, C.~A.~L. and {Garabato}, D. and {Bellas-Velidis}, I. and {Brugaletta}, E. and {Lorca}, A. and {Ordenovic}, C. and {Palicio}, P.~A. and {Sarro}, L.~M. and {Delchambre}, L. and {Drimmel}, R. and {Rybizki}, J. and {Torralba Elipe}, G. and {Korn}, A.~J. and {Recio-Blanco}, A. and {Schultheis}, M.~S. and {De Angeli}, F. and {Montegriffo}, P. and {Abreu Aramburu}, A. and {Accart}, S. and {{\'A}lvarez}, M.~A. and {Bakker}, J. and {Brouillet}, N. and {Burlacu}, A. and {Carballo}, R. and {Casamiquela}, L. and {Chiavassa}, A. and {Contursi}, G. and {Cooper}, W.~J. and {Dafonte}, C. and {Dapergolas}, A. and {de Laverny}, P. and {Dharmawardena}, T.~E. and {Edvardsson}, B. and {Le Fustec}, Y. and {Garc{\'\i}a-Lario}, P. and {Garc{\'\i}a-Torres}, M. and {Gomez}, A. and {Gonz{\'a}lez-Santamar{\'\i}a}, I. and {Hatzidimitriou}, D. and {Jean-Antoine Piccolo}, A. and {Kontiza}, M. and {Kordopatis}, G. and {Lanzafame}, A.~C. and {Lebreton}, Y. and {Licata}, E.~L. and {Lindstr{\o}m}, H.~E.~P. and {Livanou}, E. and {Magdaleno Romeo}, A. and {Manteiga}, M. and {Marocco}, F. and {Marshall}, D.~J. and {Mary}, N. and {Nicolas}, C. and {Pallas-Quintela}, L. and {Panem}, C. and {Pichon}, B. and {Poggio}, E. and {Riclet}, F. and {Robin}, C. and {Santove{\~n}a}, R. and {Silvelo}, A. and {Slezak}, I. and {Smart}, R.~L. and {Soubiran}, C. and {S{\"u}veges}, M. and {Ulla}, A. and {Utrilla}, E. and {Vallenari}, A. and {Zhao}, H. and {Zorec}, J. and {Barrado}, D. and {Bijaoui}, A. and {Bouret}, J.-C. and {Blomme}, R. and {Brott}, I. and {Cassisi}, S. and {Kochukhov}, O. and {Martayan}, C. and {Shulyak}, D. and {Silvester}, J.},
        title = "{Gaia Data Release 3. Astrophysical parameters inference system (Apsis). I. Methods and content overview}",
      journal = {\aap},
         year = 2023,
        month = jun,
       volume = {674},
          eid = {A26},
        pages = {A26},
          doi = {10.1051/0004-6361/202243688},
archivePrefix = {arXiv},
       eprint = {2206.05864},
 primaryClass = {astro-ph.GA},
       adsurl = {https://ui.adsabs.harvard.edu/abs/2023A&A...674A..26C}
}

@ARTICLE{GaiaCollaboration23,
       author = {{Gaia Collaboration} and {Vallenari}, A. and {Brown}, A.~G.~A. and {Prusti}, T. and {de Bruijne}, J.~H.~J. and {Arenou}, F. and {Babusiaux}, C. and {Biermann}, M. and {Creevey}, O.~L. and {Ducourant}, C. and {Evans}, D.~W. and {Eyer}, L. and {Guerra}, R. and {Hutton}, A. and {Jordi}, C. and {Klioner}, S.~A. and {Lammers}, U.~L. and {Lindegren}, L. and {Luri}, X. and {Mignard}, F. and {Panem}, C. and {Pourbaix}, D. and {Randich}, S. and {Sartoretti}, P. and {Soubiran}, C. and {Tanga}, P. and {Walton}, N.~A. and {Bailer-Jones}, C.~A.~L. and {Bastian}, U. and {Drimmel}, R. and {Jansen}, F. and {Katz}, D. and {Lattanzi}, M.~G. and {van Leeuwen}, F. and {Bakker}, J. and {Cacciari}, C. and {Casta{\~n}eda}, J. and {De Angeli}, F. and {Fabricius}, C. and {Fouesneau}, M. and {Fr{\'e}mat}, Y. and {Galluccio}, L. and {Guerrier}, A. and {Heiter}, U. and {Masana}, E. and {Messineo}, R. and {Mowlavi}, N. and {Nicolas}, C. and {Nienartowicz}, K. and {Pailler}, F. and {Panuzzo}, P. and {Riclet}, F. and {Roux}, W. and {Seabroke}, G.~M. and {Sordo}, R. and {Th{\'e}venin}, F. and {Gracia-Abril}, G. and {Portell}, J. and {Teyssier}, D. and {Altmann}, M. and {Andrae}, R. and {Audard}, M. and {Bellas-Velidis}, I. and {Benson}, K. and {Berthier}, J. and {Blomme}, R. and {Burgess}, P.~W. and {Busonero}, D. and {Busso}, G. and {C{\'a}novas}, H. and {Carry}, B. and {Cellino}, A. and {Cheek}, N. and {Clementini}, G. and {Damerdji}, Y. and {Davidson}, M. and {de Teodoro}, P. and {Nu{\~n}ez Campos}, M. and {Delchambre}, L. and {Dell'Oro}, A. and {Esquej}, P. and {Fern{\'a}ndez-Hern{\'a}ndez}, J. and {Fraile}, E. and {Garabato}, D. and {Garc{\'\i}a-Lario}, P. and {Gosset}, E. and {Haigron}, R. and {Halbwachs}, J.-L. and {Hambly}, N.~C. and {Harrison}, D.~L. and {Hern{\'a}ndez}, J. and {Hestroffer}, D. and {Hodgkin}, S.~T. and {Holl}, B. and {Jan{\ss}en}, K. and {Jevardat de Fombelle}, G. and {Jordan}, S. and {Krone-Martins}, A. and {Lanzafame}, A.~C. and {L{\"o}ffler}, W. and {Marchal}, O. and {Marrese}, P.~M. and {Moitinho}, A. and {Muinonen}, K. and {Osborne}, P. and {Pancino}, E. and {Pauwels}, T. and {Recio-Blanco}, A. and {Reyl{\'e}}, C. and {Riello}, M. and {Rimoldini}, L. and {Roegiers}, T. and {Rybizki}, J. and {Sarro}, L.~M. and {Siopis}, C. and {Smith}, M. and {Sozzetti}, A. and {Utrilla}, E. and {van Leeuwen}, M. and {Abbas}, U. and {{\'A}brah{\'a}m}, P. and {Abreu Aramburu}, A. and {Aerts}, C. and {Aguado}, J.~J. and {Ajaj}, M. and {Aldea-Montero}, F. and {Altavilla}, G. and {{\'A}lvarez}, M.~A. and {Alves}, J. and {Anders}, F. and {Anderson}, R.~I. and {Anglada Varela}, E. and {Antoja}, T. and {Baines}, D. and {Baker}, S.~G. and {Balaguer-N{\'u}{\~n}ez}, L. and {Balbinot}, E. and {Balog}, Z. and {Barache}, C. and {Barbato}, D. and {Barros}, M. and {Barstow}, M.~A. and {Bartolom{\'e}}, S. and {Bassilana}, J.-L. and {Bauchet}, N. and {Becciani}, U. and {Bellazzini}, M. and {Berihuete}, A. and {Bernet}, M. and {Bertone}, S. and {Bianchi}, L. and {Binnenfeld}, A. and {Blanco-Cuaresma}, S. and {Blazere}, A. and {Boch}, T. and {Bombrun}, A. and {Bossini}, D. and {Bouquillon}, S. and {Bragaglia}, A. and {Bramante}, L. and {Breedt}, E. and {Bressan}, A. and {Brouillet}, N. and {Brugaletta}, E. and {Bucciarelli}, B. and {Burlacu}, A. and {Butkevich}, A.~G. and {Buzzi}, R. and {Caffau}, E. and {Cancelliere}, R. and {Cantat-Gaudin}, T. and {Carballo}, R. and {Carlucci}, T. and {Carnerero}, M.~I. and {Carrasco}, J.~M. and {Casamiquela}, L. and {Castellani}, M. and {Castro-Ginard}, A. and {Chaoul}, L. and {Charlot}, P. and {Chemin}, L. and {Chiaramida}, V. and {Chiavassa}, A. and {Chornay}, N. and {Comoretto}, G. and {Contursi}, G. and {Cooper}, W.~J. and {Cornez}, T. and {Cowell}, S. and {Crifo}, F. and {Cropper}, M. and {Crosta}, M. and {Crowley}, C. and {Dafonte}, C. and {Dapergolas}, A. and {David}, M. and {David}, P. and {de Laverny}, P. and {De Luise}, F. and {De March}, R.},
        title = "{Gaia Data Release 3. Summary of the content and survey properties}",
      journal = {\aap},
         year = 2023,
        month = jun,
       volume = {674},
          eid = {A1},
        pages = {A1},
          doi = {10.1051/0004-6361/202243940},
archivePrefix = {arXiv},
       eprint = {2208.00211},
 primaryClass = {astro-ph.GA},
       adsurl = {https://ui.adsabs.harvard.edu/abs/2023A&A...674A...1G}
}

@ARTICLE{Temmink23,
       author = {{Temmink}, Milou and {Snellen}, Ignas A.~G.},
        title = "{Occurrence rate of hot Jupiters orbiting red giant stars}",
      journal = {\aap},
         year = 2023,
        month = feb,
       volume = {670},
          eid = {A26},
        pages = {A26},
          doi = {10.1051/0004-6361/202244180},
archivePrefix = {arXiv},
       eprint = {2212.10922},
 primaryClass = {astro-ph.EP},
       adsurl = {https://ui.adsabs.harvard.edu/abs/2023A&A...670A..26T}
}

@ARTICLE{Zinn23,
       author = {{Zinn}, Joel C. and {Pinsonneault}, Marc H. and {Bildsten}, Lars and {Stello}, Dennis},
        title = "{The effect of the adiabatic assumption on asteroseismic scaling relations for luminous red giants}",
      journal = {\mnras},
         year = 2023,
        month = nov,
       volume = {525},
       number = {4},
        pages = {5540-5553},
          doi = {10.1093/mnras/stad2560},
archivePrefix = {arXiv},
       eprint = {2308.09854},
 primaryClass = {astro-ph.SR},
       adsurl = {https://ui.adsabs.harvard.edu/abs/2023MNRAS.525.5540Z}
}

@ARTICLE{Malla24,
       author = {{Malla}, Sai Prathyusha and {Stello}, Dennis and {Montet}, Benjamin T. and {Huber}, Daniel and {Hon}, Marc and {Bedding}, Timothy R. and {Reyes}, Claudia and {Hey}, Daniel R.},
        title = "{Benchmarking the spectroscopic masses of 249 evolved stars using asteroseismology with TESS}",
      journal = {\mnras},
         year = 2024,
        month = nov,
       volume = {534},
       number = {3},
        pages = {1775-1786},
          doi = {10.1093/mnras/stae2179},
archivePrefix = {arXiv},
       eprint = {2409.11736},
 primaryClass = {astro-ph.SR},
       adsurl = {https://ui.adsabs.harvard.edu/abs/2024MNRAS.534.1775M}
}

@ARTICLE{Moedas24,
       author = {{Moedas}, Nuno and {Bossini}, Diego and {Deal}, Morgan and {Cunha}, Margarida S.},
        title = "{Characterisation of FG-type stars with improved transport of chemical elements}",
      journal = {\aap},
         year = 2024,
        month = apr,
       volume = {684},
          eid = {A113},
        pages = {A113},
          doi = {10.1051/0004-6361/202348506},
archivePrefix = {arXiv},
       eprint = {2401.14924},
 primaryClass = {astro-ph.SR},
       adsurl = {https://ui.adsabs.harvard.edu/abs/2024A&A...684A.113M}
}

@ARTICLE{GodoyRivera25,
       author = {{Godoy-Rivera}, D. and {Mathur}, S. and {Garc{\'\i}a}, R.~A. and {Pinsonneault}, M.~H. and {Santos}, {\^A}. R.~G. and {Beck}, P.~G. and {Grossmann}, D.~H. and {Schimak}, L. and {Bedell}, M. and {Merc}, J. and {Escorza}, A.},
        title = "{Kepler meets Gaia DR3: Homogeneous extinction-corrected color-magnitude diagram and binary classification}",
      journal = {\aap},
         year = 2025,
        month = apr,
       volume = {696},
          eid = {A243},
        pages = {A243},
          doi = {10.1051/0004-6361/202348735},
archivePrefix = {arXiv},
       eprint = {2501.18719},
 primaryClass = {astro-ph.SR},
       adsurl = {https://ui.adsabs.harvard.edu/abs/2025A&A...696A.243G}
}

@ARTICLE{Bryant25,
       author = {{Bryant}, Edward M. and {Van Eylen}, Vincent},
        title = "{Determining the impact of post-main-sequence stellar evolution on the transiting giant planet population}",
      journal = {\mnras},
         year = 2025,
        month = nov,
       volume = {544},
       number = {1},
        pages = {1186-1214},
          doi = {10.1093/mnras/staf1771},
archivePrefix = {arXiv},
       eprint = {2511.02896},
 primaryClass = {astro-ph.EP},
       adsurl = {https://ui.adsabs.harvard.edu/abs/2025MNRAS.544.1186B}
}

@ARTICLE{Figueira25,
       author = {{Figueira}, P. and {Faria}, J.~P. and {Silva}, A.~M. and {Castro-Gonz{\'a}lez}, A. and {Gomes da Silva}, J. and {Sousa}, S.~G. and {Bossini}, D. and {Zapatero-Osorio}, M.~R. and {Balsalobre-Ruza}, O. and {Lillo-Box}, J. and {Tabernero}, H.~M. and {Adibekyan}, V. and {Allart}, R. and {Benatti}, S. and {Bouchy}, F. and {Cabral}, A. and {Cristiani}, S. and {Dumusque}, X. and {Gonz{\'a}lez-Hern{\'a}ndez}, J.~I. and {Hara}, N. and {Lo Curto}, G. and {Lovis}, C. and {Mehner}, A. and {Molaro}, P. and {Pepe}, F. and {Santos}, N.~C. and {S{\'e}gransan}, D. and {Sosnowska}, D. and {Rebolo}, R. and {Mascare{\~n}o}, A. Su{\'a}rez and {Sozzetti}, A. and {Udry}, S. and {Wehbe}, B.},
        title = "{A comprehensive study on radial velocity signals using ESPRESSO: Pushing precision to the 10 cm/s level}",
      journal = {\aap},
         year = 2025,
        month = aug,
       volume = {700},
          eid = {A174},
        pages = {A174},
          doi = {10.1051/0004-6361/202553869},
archivePrefix = {arXiv},
       eprint = {2507.07514},
 primaryClass = {astro-ph.EP},
       adsurl = {https://ui.adsabs.harvard.edu/abs/2025A&A...700A.174F}
}

@ARTICLE{Pinsonneault25,
       author = {{Pinsonneault}, Marc H. and {Zinn}, Joel C. and {Tayar}, Jamie and {Serenelli}, Aldo and {Garc{\'\i}a}, Rafael A. and {Mathur}, Savita and {Vrard}, Mathieu and {Elsworth}, Yvonne P. and {Mosser}, Benoit and {Stello}, Dennis and {Bell}, Keaton J. and {Bugnet}, Lisa and {Corsaro}, Enrico and {Gaulme}, Patrick and {Hekker}, Saskia and {Hon}, Marc and {Huber}, Daniel and {Kallinger}, Thomas and {Cao}, Kaili and {Johnson}, Jennifer A. and {Liagre}, Bastien and {Patton}, Rachel A. and {Santos}, {\^A}ngela R.~G. and {Basu}, Sarbani and {Beck}, Paul G. and {Beers}, Timothy C. and {Chaplin}, William J. and {Cunha}, Katia and {Frinchaboy}, Peter M. and {Girardi}, L{\'e}o and {Godoy-Rivera}, Diego and {Holtzman}, Jon A. and {J{\"o}nsson}, Henrik and {M{\'e}sz{\'a}ros}, Szabolcs and {Reyes}, Claudia and {Rix}, Hans-Walter and {Shetrone}, Matthew and {Smith}, Verne V. and {Spoo}, Taylor and {Stassun}, Keivan G. and {Wang}, Ji},
        title = "{APOKASC-3: The Third Joint Spectroscopic and Asteroseismic Catalog for Evolved Stars in the Kepler Fields}",
      journal = {\apjs},
         year = 2025,
        month = feb,
       volume = {276},
       number = {2},
          eid = {69},
        pages = {69},
          doi = {10.3847/1538-4365/ad9fef},
archivePrefix = {arXiv},
       eprint = {2410.00102},
 primaryClass = {astro-ph.SR},
       adsurl = {https://ui.adsabs.harvard.edu/abs/2025ApJS..276...69P}
}

@ARTICLE{Vrard25,
       author = {{Vrard}, M. and {Pinsonneault}, M.~H. and {Elsworth}, Y. and {Hon}, M. and {Kallinger}, T. and {Kuszlewicz}, J. and {Mosser}, B. and {Garc{\'\i}a}, R.~A. and {Tayar}, J. and {Bennett}, R. and {Cao}, K. and {Hekker}, S. and {Loyer}, L. and {Mathur}, S. and {Stello}, D.},
        title = "{Red giant evolutionary status determination: The complete Kepler catalog}",
      journal = {\aap},
         year = 2025,
        month = may,
       volume = {697},
          eid = {A165},
        pages = {A165},
          doi = {10.1051/0004-6361/202452635},
archivePrefix = {arXiv},
       eprint = {2411.03101},
 primaryClass = {astro-ph.SR},
       adsurl = {https://ui.adsabs.harvard.edu/abs/2025A&A...697A.165V}
}

@ARTICLE{Figueira26,
       author = {{Figueira}, P. and {Fontanet}, E. and {Faria}, J.~P. and {Esseldeurs}, M. and {Friden}, E. and {Leleu}, A. and {Luque}, R. and {Ottoni}, G. and {S{\'e}gransan}, D. and {Stalport}, M. and et al.},
        title = "{CORALIE radial-velocity search for companions around evolved stars (CASCADES): V. Three planetary companions and achievable precision}",
      journal = {\aap},
         year = 2026,
        month = aug,
       volume = {712},
          eid = {A143},
        pages = {A143},
          doi = {10.1051/0004-6361/202659966},
archivePrefix = {arXiv},
       eprint = {2606.09072},
 primaryClass = {astro-ph.EP},
       adsurl = {https://scixplorer.org/abs/2026A&A...712A.143F}
}

\begin{appendix}

\nolinenumbers

%-------------------------------------------------------------------

\section{Transition frequencies between stellar evolutionary stages}\label{App:trans_coeffs}

The transition frequencies were fitted independently for each metallicity
using cubic polynomials of the form

\begin{equation}
y(M)=a_3M^3+a_2M^2+a_1M+a_0,
\end{equation}

where $M$ is the stellar mass in units of M$_\odot$, and $y$ represents
either $\Delta\nu$ or $\nu_{\rm max}$ (in $\mu$Hz). 

\subsection{Transition from BaSTI Isochrones}

We used BaSTI \citep{Hidalgo18} models from their public interface\footnote{\url{http://basti-iac.oa-abruzzo.inaf.it/tracks.html}}.
We adopt the reference solar-scaled BaSTI composition ([$Fe/H]=+0.06, Y=0.2695, Z=0.017210$), including core overshooting, Reimers mass loss with $\eta=0.3$, and atomic diffusion \citep{Hidalgo18}, consistent with the BaSTI models underlying the \textit{Gaia} DR3 FLAME parameter determination. We additionally consider four variations of the canonical model: without overshooting and with diffusion, with overshooting and without diffusion, and with overshoot and diffusion but models with [Fe/H]$=\pm0.3$, to test the sensitivity of the transition calibration to these model assumptions. These models were downloaded from the interface, and not interpolated.

For the BaSTI calibration, we identify the MS--SG and SG--RGB transitions with key points 7 and 8, respectively, following the evolutionary-stage definitions adopted for the normalized BaSTI tracks \citep{Pietrinferni04, Pietrinferni06, Hidalgo18}. Key point 7 corresponds to the end of core H-burning (\(X_{\rm c}=0\)) for low-mass models, or to the maximum MS luminosity for higher-mass models, while key point 8 marks the base of the red-giant branch or the corresponding minimum in luminosity. We evaluate the stellar mass at each transition point when calibrating the transition frequencies.

\begin{figure*}
    \centering
    \includegraphics[width=0.8\textwidth]{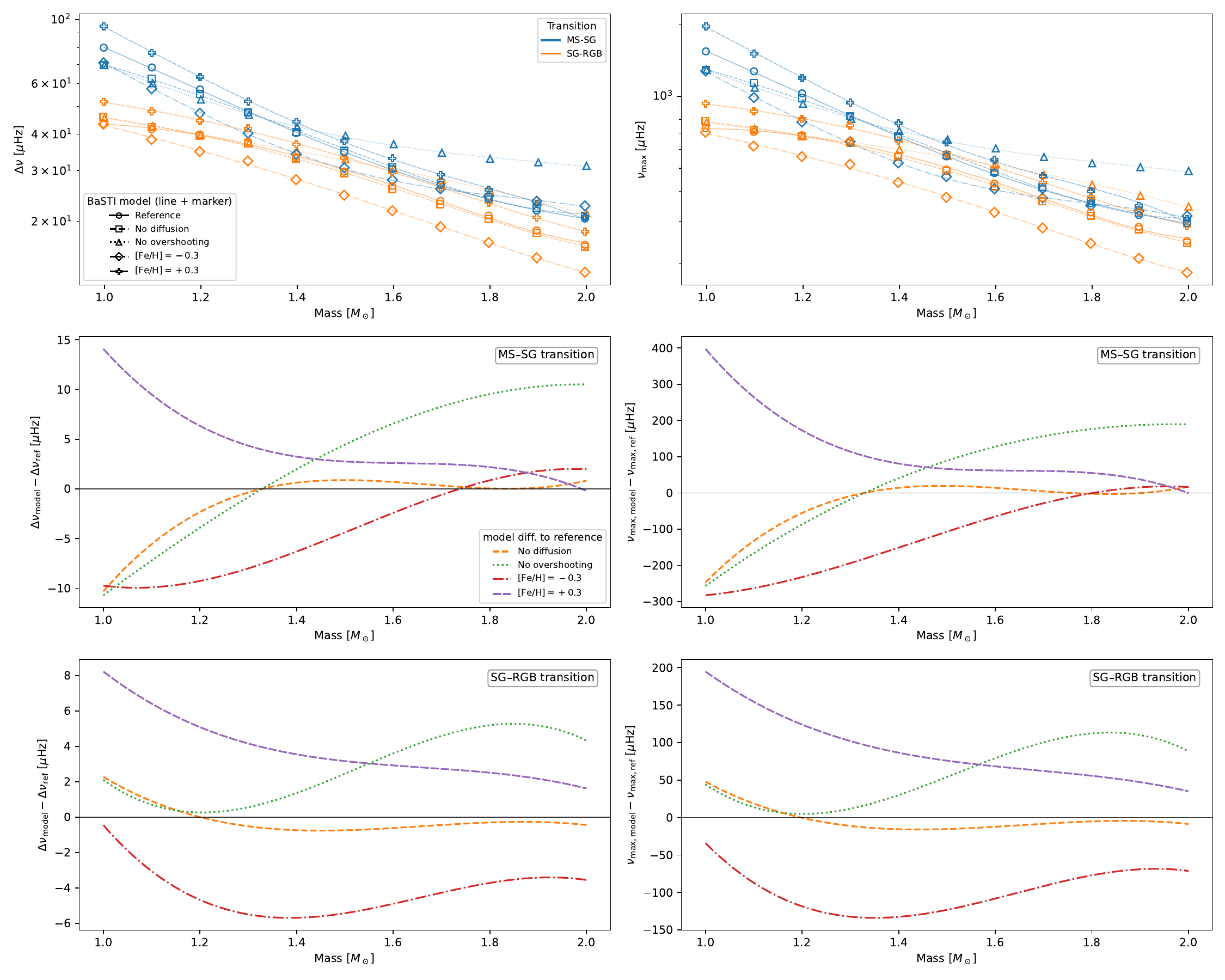}
    \caption{Calibration of the seismic evolutionary transitions as a function of stellar mass for the BaSTI reference model and alternative model configurations. The upper panels show the transition values of $\Delta\nu$ (\textit{left}) and $\nu_{\max}$ (\textit{right}) for the MS–SG and SG–RGB transitions. The markers represent the transition values measured from the evolutionary tracks, while the lines show the corresponding cubic polynomial fits. Colours distinguish the two evolutionary transitions, and marker shapes and line styles identify the BaSTI model configurations. The middle and bottom panels show, respectively, the differences between the fitted relations for each alternative model and the reference model for the MS–SG and SG–RGB transitions.}
    \label{fig:BaSTI}
\end{figure*}

The corresponding values of $\Delta\nu$ and $\nu_{\rm max}$ were extracted and fitted as a function of stellar mass with third-order polynomials, independently for each model. Figure~\ref{fig:BaSTI} shows the resulting calibrations.

The sensitivity tests show that the largest deviations from the reference calibration are associated with changes in the treatment of core overshooting and diffusion, particularly at the lower and upper ends of the 1--2\,M$_\odot$ range. Variations in the treatment of overshooting, diffusion, and chemical composition produce deviations of up to $\sim14\,\mu\mathrm{Hz}$ in $\Delta\nu$ and $\sim400\,\mu\mathrm{Hz}$ in $\nu_{\max}$, with the largest individual differences occurring at the low-mass end for the metal-rich models.
The fitted coefficients for each model are listed in Tables\,\ref{tab:BASTIdeltanu_coefficients} and \,\ref{tab:BASTInumax_coefficients}.

\begin{table*}
\caption{Coefficients of the cubic polynomial used to determine the evolutionary transition in $\Delta\nu$ using BaSTI tracks.}
\centering
\begin{tabular}{lllrrrr}
\hline
Model & [Fe/H] & Transition & $a_3$ & $a_2$ & $a_1$ & $a_0$\\
\hline
Reference & +0.06 & MS--SG & -2.953e+01 & 1.953e+02 & -4.389e+02 & 3.532e+02 \\
Reference & +0.06 & SG--RGB & 3.415e+01 & -1.536e+02 & 1.953e+02 & -3.239e+01 \\
No diffusion & +0.06 & MS--SG & 1.536e+01 & -2.922e+01 & -6.843e+01 & 1.521e+02 \\
No diffusion & +0.06 & SG--RGB & 2.030e+01 & -8.472e+01 & 8.271e+01 & 2.739e+01 \\
No overshooting & +0.06 & MS--SG & -3.687e+01 & 2.101e+02 & -4.107e+02 & 3.069e+02 \\
No overshooting & +0.06 & SG--RGB & -3.282e+00 & 1.783e+01 & -5.490e+01 & 8.587e+01 \\
$\mathrm[Fe/H]=-0.3$ & -0.30 & MS--SG & -6.187e+01 & 3.428e+02 & -6.434e+02 & 4.328e+02 \\
$\mathrm[Fe/H]=-0.3$ & -0.30 & SG--RGB & 4.745e+00 & -7.622e+00 & -4.005e+01 & 8.589e+01 \\
$\mathrm[Fe/H]=+0.3$ & +0.30 & MS--SG & -7.563e+01 & 4.195e+02 & -8.031e+02 & 5.534e+02 \\
$\mathrm[Fe/H]=+0.3$ & +0.30 & SG--RGB & 1.967e+01 & -8.145e+01 & 7.346e+01 & 3.996e+01 \\
\hline
\end{tabular}
\label{tab:BASTIdeltanu_coefficients}
\end{table*}

\begin{table*}
\caption{Same as Table\,\ref{tab:BASTIdeltanu_coefficients} for $\nu_{\rm max}$.}
\centering
\begin{tabular}{lllrrrr}
\hline
Model & [Fe/H] & Transition & $a_3$ & $a_2$ & $a_1$ & $a_0$\\
\hline
Reference & +0.06 & MS--SG & -9.138e+02 & 5.547e+03 & -1.150e+04 & 8.405e+03 \\
Reference & +0.06 & SG--RGB & 8.037e+02 & -3.656e+03 & 4.863e+03 & -1.279e+03 \\
No diffusion & +0.06 & MS--SG & 1.904e+02 & 4.060e+01 & -2.441e+03 & 3.505e+03 \\
No diffusion & +0.06 & SG--RGB & 4.997e+02 & -2.148e+03 & 2.411e+03 & 1.739e+01 \\
No overshooting & +0.06 & MS--SG & -8.671e+02 & 4.846e+03 & -9.274e+03 & 6.580e+03 \\
No overshooting & +0.06 & SG--RGB & -3.993e+01 & 1.894e+02 & -7.227e+02 & 1.350e+03 \\
$\mathrm{[Fe/H]}=-0.3$ & -0.30 & MS--SG & -1.462e+03 & 7.908e+03 & -1.444e+04 & 9.258e+03 \\
$\mathrm{[Fe/H]}=-0.3$ & -0.30 & SG--RGB & 1.390e+02 & -3.827e+02 & -3.405e+02 & 1.283e+03 \\
$\mathrm{[Fe/H]}=+0.3$ & +0.30 & MS--SG & -2.179e+03 & 1.177e+04 & -2.171e+04 & 1.406e+04 \\
$\mathrm{[Fe/H]}=+0.3$ & +0.30 & SG--RGB & 5.168e+02 & -2.208e+03 & 2.369e+03 & 2.497e+02 \\
\hline
\end{tabular}
\label{tab:BASTInumax_coefficients}
\end{table*}

\subsection{Transition from MIST Isochrones}

We downloaded MIST \citep{Choi16, Dotter16} interpolation tracks v.2.5 from the MIST website\footnote{\url{https://mist.science/interp_tracks.html}}. In our analysis we assumed $v/v_{\mathrm{crit}}$=0.0.

\begin{figure*}
    \centering
    \includegraphics[width=0.8\textwidth]{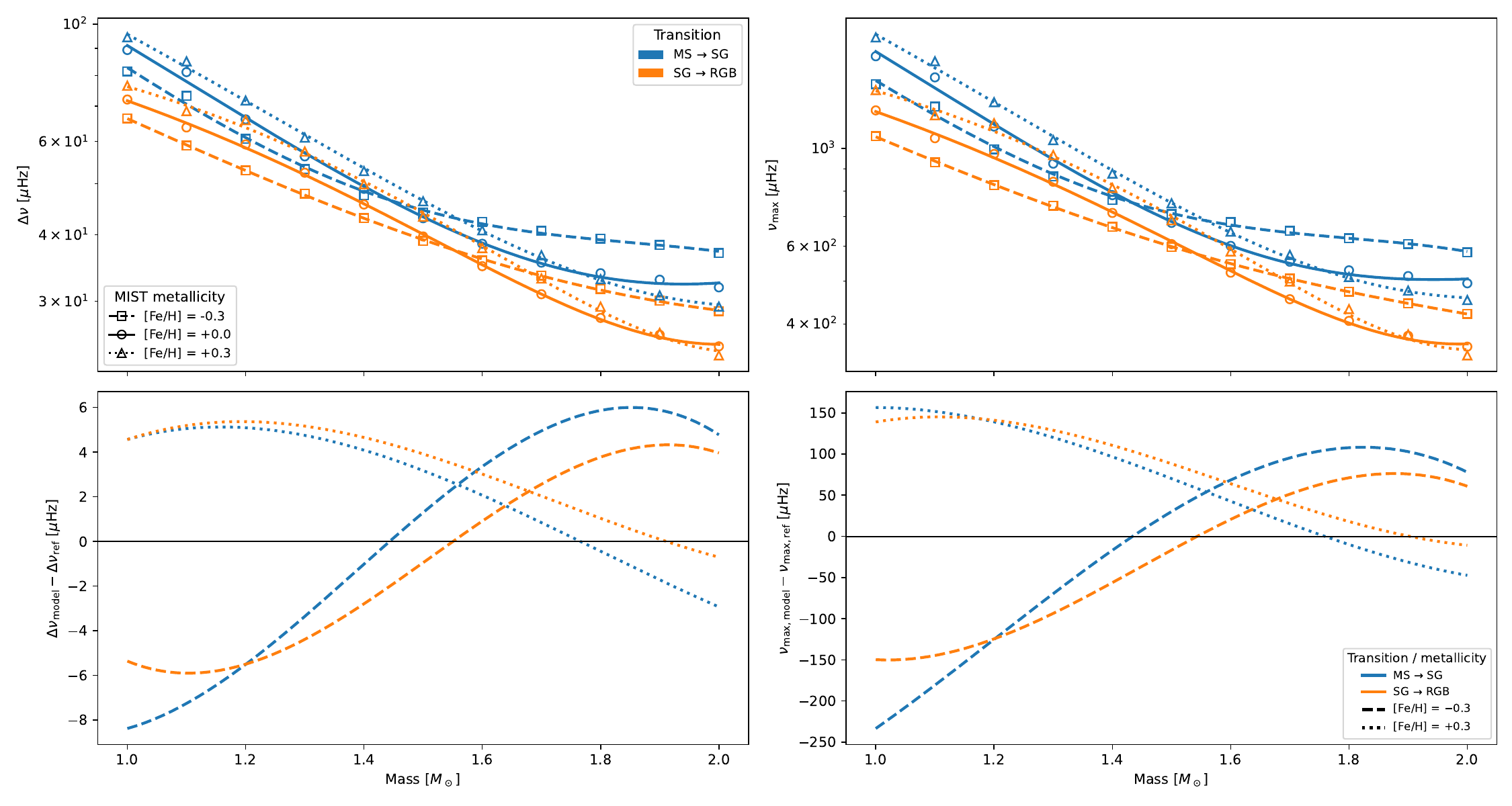}
    \caption{Same as Fig.\,\ref{fig:BaSTI}, calculated using MIST evolutionary tracks.}
    \label{fig:MIST}
\end{figure*}

We considered tracks spanning the mass range $1.0$--$2.0\,M_\odot$, in steps of $0.1\,M_\odot$, and three representative metallicities, [Fe/H]$=-0.3$, $0.0$, and $+0.3$. For each track, the MS--SG transition was identified with the exhaustion of central hydrogen, and the SG--RGB transition was defined as the onset of the RGB according to the MIST evolutionary classification. The corresponding values of $\Delta\nu$ and $\nu_{\rm max}$ were extracted and fitted as a function of stellar mass with third-order polynomials, independently for each metallicity. Figure~\ref{fig:MIST} shows the resulting calibrations. The transition frequencies depend primarily on stellar mass, with only a comparatively weak dependence on metallicity over the range explored; the fitted relations reproduce the MIST values with a root-mean-square scatter better than $\sim5\,\mu$Hz in $\Delta\nu$ and $\sim100\,\mu$Hz in $\nu_{\rm max}$, with solar values produced a much lower scatter. The fitted coefficients
are listed in Tables\,\ref{tab:MISTdeltanu_coefficients} and \,\ref{tab:MISTnumax_coefficients}.

\begin{table*}
\caption{Coefficients of the cubic polynomial used to determine the evolutionary transition in $\Delta\nu$ using MIST tracks.}
\centering
\begin{tabular}{llrrrr}
\hline
[Fe/H] & Transition & $a_3$ & $a_2$ & $a_1$ & $a_0$\\
\hline
-0.3 & MS--SG & -5.628e+01 & 3.151e+02 & -5.967e+02 & 4.207e+02 \\
-0.3 & SG--RGB & -1.102e+01 & 8.317e+01 & -2.099e+02 & 2.040e+02 \\
\hline
+0.0 & MS--SG & -2.001e+01 & 1.642e+02 & -4.112e+02 & 3.581e+02 \\
+0.0 & SG--RGB & 2.732e+01 & -9.038e+01 & 3.308e+01 & 1.017e+02 \\
\hline
+0.3 & MS--SG & -9.202e+00 & 1.061e+02 & -3.202e+02 & 3.189e+02 \\
+0.3 & SG--RGB & 3.951e+01 & -1.532e+02 & 1.309e+02 & 5.900e+01 \\
\hline
\end{tabular}
\label{tab:MISTdeltanu_coefficients}
\end{table*}

\begin{table*}
\caption{Same as Table\,\ref{tab:MISTdeltanu_coefficients} for $\nu_{\rm max}$.}
\centering
\begin{tabular}{llrrrr}
\hline
[Fe/H] & Transition & $a_3$ & $a_2$ & $a_1$ & $a_0$\\
\hline
-0.3 & MS--SG & -1.260e+03 & 6.836e+03 & -1.253e+04 & 8.381e+03 \\
-0.3 & SG--RGB & -3.135e+02 & 1.983e+03 & -4.396e+03 & 3.790e+03 \\
\hline
+0.0 & MS--SG & -7.790e+02 & 5.105e+03 & -1.101e+04 & 8.348e+03 \\
+0.0 & SG--RGB & 4.088e+02 & -1.156e+03 & -2.452e+02 & 2.206e+03 \\
\hline
+0.3 & MS--SG & -5.014e+02 & 3.793e+03 & -9.227e+03 & 7.751e+03 \\
+0.3 & SG--RGB & 7.560e+02 & -2.815e+03 & 2.151e+03 & 1.260e+03 \\
\hline
\end{tabular}
\label{tab:MISTnumax_coefficients}
\end{table*}

\subsection{Impact of model choices and assumptions}

The BaSTI sensitivity tests presented above show that changes in the treatment of core overshooting, atomic diffusion, and chemical composition can produce differences of up to $\sim14\,\mu$Hz in $\Delta\nu$ and $\sim400\,\mu$Hz in $\nu_{\rm max}$ relative to the reference calibration. The comparison with the MIST calibrations provides an additional estimate of the systematic dependence on the choice of stellar-evolution models. The BaSTI and MIST relations are not identical, reflecting differences in the underlying stellar-evolution prescriptions as well as in the definition and location of the evolutionary transition points. These model-to-model differences are therefore a systematic effect and are not included in the formal uncertainties propagated from the stellar parameters.

For comparison, we estimate the size of the formal uncertainty in the seismic quantities for representative uncertainties of 5\% in stellar mass, 4\% in radius, and 2\% in effective temperature. Propagating these uncertainties through the scaling relations gives $\sigma_{\Delta\nu}/\Delta\nu \simeq$~6.5, and $\sigma_{\nu_{\rm max}} / \nu_{\rm max} \simeq$~9.4\%. The contributions from the uncertainties in the adopted solar reference
values are negligible compared with these values. Thus, for typical stellar parameters, uncertainties of this magnitude correspond to approximately $6.5\,\mu$Hz in $\Delta\nu$ at $\Delta\nu=100\,\mu$Hz and $94\,\mu$Hz in $\nu_{\rm max}$ at
$\nu_{\rm max}=1000\,\mu$Hz. Systematic differences associated with the choice of evolutionary model are comparable to, and in some cases substantially larger than, the formal uncertainties propagated from the stellar parameters, particularly for $\nu_{\rm max}$. An uncertainty inflation factor of order four (i.e, with mass up to 20\%) would be necessary to bring the formal uncertainties to a scale comparable to the largest model-dependent differences, particularly for $\nu_{\rm max}$.

We adopt the reference BaSTI calibration for \texttt{seca}, consistent with the BaSTI models underlying the Gaia DR3 FLAME parameter determination. The alternative BaSTI models and the MIST calibration are used to quantify the sensitivity of the transition frequencies to the adopted evolutionary prescriptions. This model dependence is therefore treated separately from the formal propagation of the uncertainties in the stellar fundamental parameters.

%-------------------------------------------------------------------

\section{Propagation of uncertainties to asteroseismic quantities}
\label{App:uncertainties}

The stellar-parameter and solar-reference uncertainties are propagated through the standard
asteroseismic scaling relations. Neglecting correlations between the stellar
parameters and between the stellar and solar-reference quantities, standard error propagation gives

\begin{equation}
\left(\frac{\sigma_{\Delta\nu}}{\Delta\nu}\right)^2
\simeq
\left(\frac{\sigma_{\Delta\nu_\odot}}
{\Delta\nu_\odot}\right)^2
+
\frac{1}{4}
\left(\frac{\sigma_M}{M}\right)^2
+
\frac{9}{4}
\left(\frac{\sigma_R}{R}\right)^2,
\end{equation}
and
\begin{equation}
\left(\frac{\sigma_{\nu_{\max}}}{\nu_{\max}}\right)^2
\simeq
\frac{\sigma_{\nu_{\max,\odot}}}
{\nu_{\max,\odot}})^2
+
\left(\frac{\sigma_M}{M}\right)^2
+
4\left(\frac{\sigma_R}{R}\right)^2
+
\frac{1}{4}
\left(\frac{\sigma_{T_{\rm eff}}}{T_{\rm eff}}\right)^2.
\end{equation}

{For the adopted solar reference values, the corresponding fractional
uncertainties are $0.07\%$ for $\Delta\nu_\odot$ and $1.0\%$ for
$\nu_{\max,\odot}$. The latter therefore provides a small but non-negligible
contribution to the propagated $\nu_{\max}$ uncertainty.}

The propagated uncertainties are used to assess the robustness of the
reference-model classification. For each asteroseismic parameter, we
consider the interval defined by the reference value and its propagated
$2\sigma$ uncertainty and check whether this interval crosses an
evolutionary threshold. A warning is issued when the corresponding
classification could therefore change within the adopted uncertainties.

%-------------------------------------------------------------------

\section{Dependence of the $\Delta\nu$--$\nu_{\max}$ relation on stellar
parameters}
\label{App:dnu_numax}

The standard asteroseismic scaling relations give
\begin{equation}
\Delta\nu \propto M^{1/2}R^{-3/2}
\end{equation}
and
\begin{equation}
\nu_{\max} \propto M R^{-2}T_{\rm eff}^{-1/2}.
\end{equation}
Eliminating the stellar radius yields
\begin{equation}
\Delta\nu \propto
\nu_{\max}^{3/4} M^{-1/4} T_{\rm eff}^{3/8}.
\end{equation}
Thus, the canonical exponent of $3/4$ is recovered only when the
distributions of mass and effective temperature are sufficiently narrow.

For the two samples considered here, we parameterize the correlations of
mass and effective temperature with $\nu_{\max}$ as
\begin{equation}
M \propto \nu_{\max}^{\beta_M},
\qquad
T_{\rm eff}\propto\nu_{\max}^{\beta_T}.
\end{equation}
The expected slope in the $\Delta\nu$--$\nu_{\max}$ plane is then
\begin{equation}
\alpha =
\frac{3}{4}
-\frac{1}{4}\beta_M
+\frac{3}{8}\beta_T.
\end{equation}

For the MS sample, we find $\beta_M=-0.1807$ and $\beta_T=-0.0444$, giving $\alpha=0.7785$, in exact agreement with the direct least-squares fit. For the evolved sample, $\beta_M=-0.3842$ and $\beta_T=+0.0644$, yielding $\alpha=0.8702$, again reproducing the measured slope. The steeper relation observed for the evolved population therefore results from its different mass and effective-temperature distributions, rather than from a departure from the underlying $3/4$ dependence.

This can be demonstrated directly by defining
\begin{equation}
\Delta\nu_{\rm corr}
=
\Delta\nu\,M^{1/4}T_{\rm eff}^{-3/8}.
\end{equation}
Fitting $\Delta\nu_{\rm corr}$ against $\nu_{\max}$ gives a slope of
$0.75$ for both populations, confirming that the apparent difference in
the uncorrected slopes is produced by the stellar-parameter distributions.

%-------------------------------------------------------------------

\section{\texttt{seca} classification for different samples}\label{App:secaclass}

\begin{figure*}
    \centering
    \includegraphics[width=0.8\textwidth]{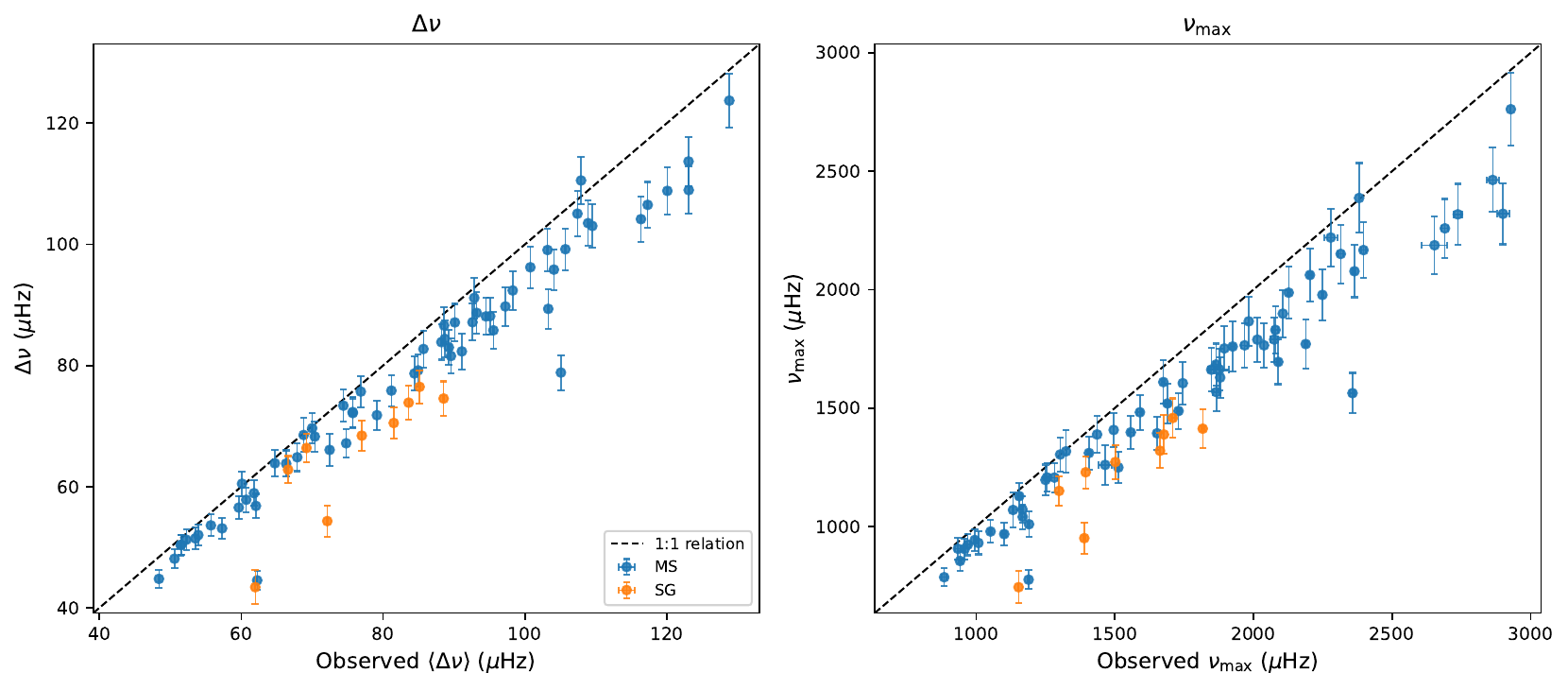}
    \caption{Comparison between the seismic quantities predicted by our method and the observed values from the LEGACY sample \cite{SilvaAguirre17} and \cite{Huber13} for the stars of \cite{Moedas24}. The left and right panels show $\Delta\nu$ and $\nu_{\max}$, respectively.}
    \label{fig:moedas24_seismic}
\end{figure*}

\begin{figure*}
    \centering
    \includegraphics[width=0.5\textwidth]{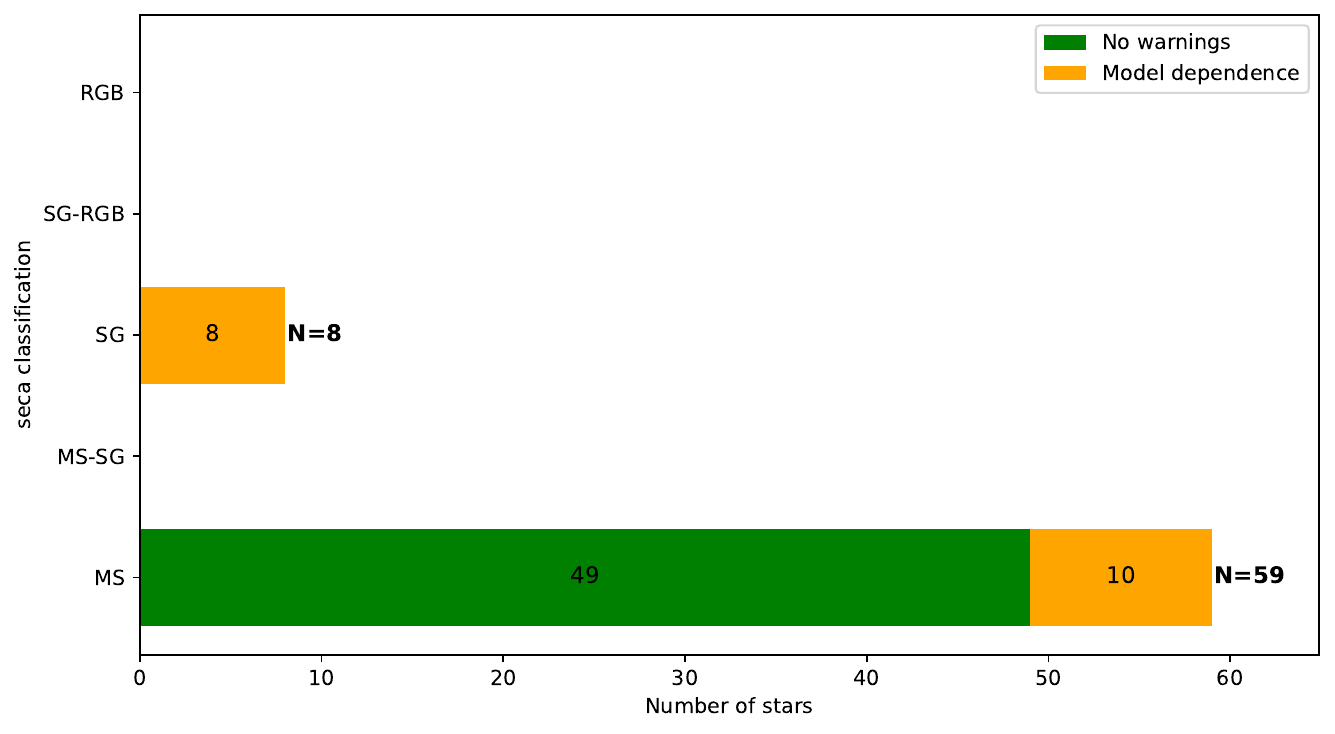}
    \caption{\texttt{seca} classification for the selected MS stars of \cite{Moedas24}.}
    \label{fig:moedas24_class}
\end{figure*}

\begin{figure*}
    \centering
    \includegraphics[width=0.8\textwidth]{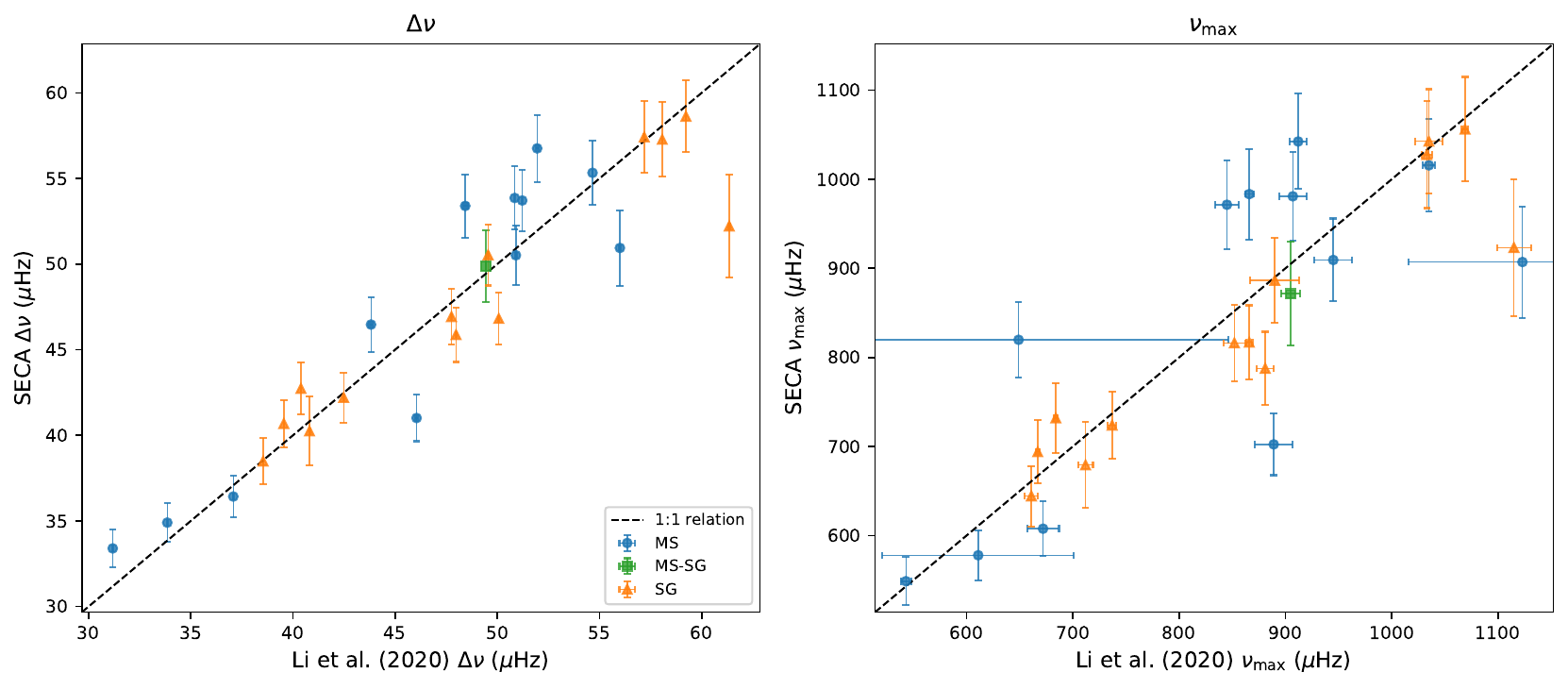}
    \caption{Comparison between the seismic quantities predicted by our method and values provided by \cite{Li20}.}
    \label{fig:li20_seismic}
\end{figure*}

\begin{figure*}
    \centering
    \includegraphics[width=0.5\textwidth]{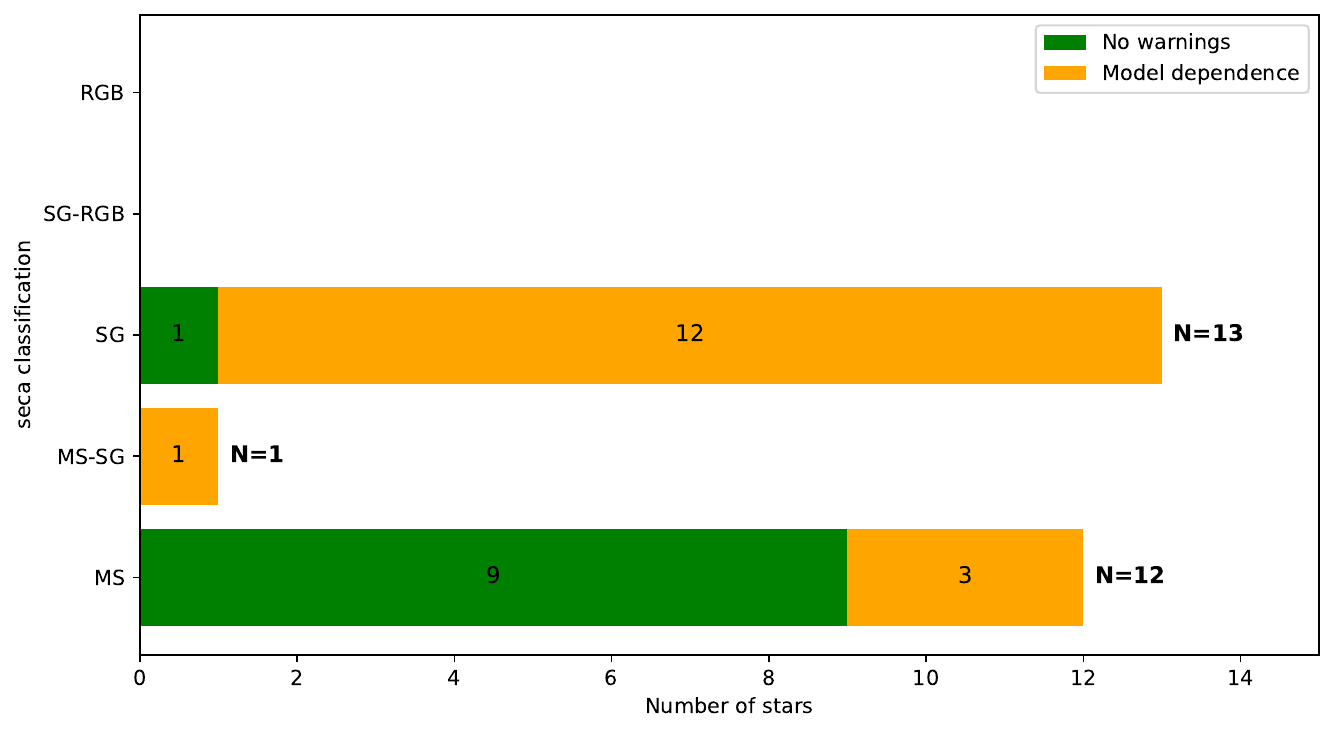}
    \caption{Same as Fig.~\ref{fig:moedas24_seismic} for the selected SG stars of \cite{Li20}.}
    \label{fig:li20_class}
\end{figure*}

\begin{figure*}
    \centering
    \includegraphics[width=0.8\textwidth]{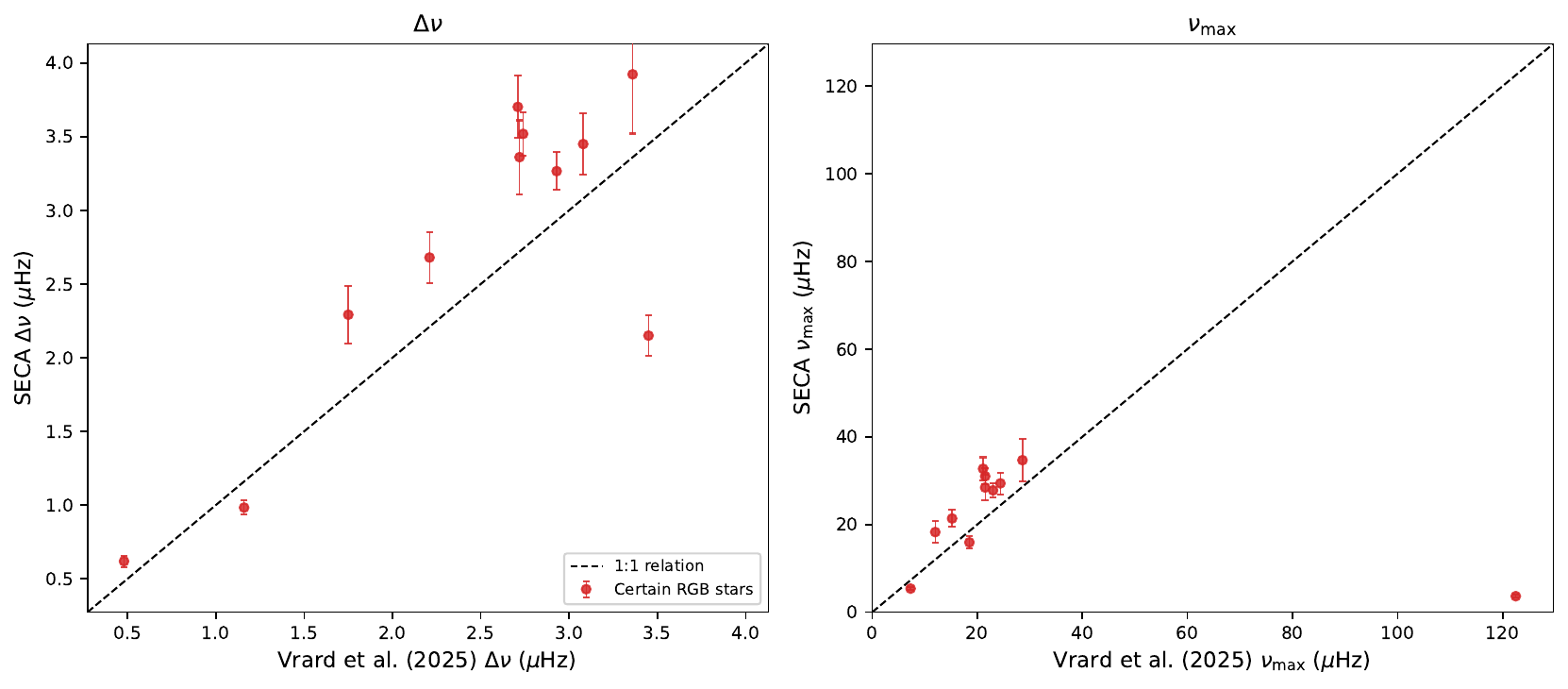}
    \caption{Same as Fig.~\ref{fig:moedas24_seismic} for the selected certain RGB stars of \cite{Vrard25}.}
    \label{fig:vrard25_seismic}
\end{figure*}

We present the \texttt{seca} classification for different samples. In Table~\ref{Tab:FLAMEstage_seca} we present the percentage of stars of the \textit{evolved stars} sample classified as MS, SG, RBG, or transition objects as function of \texttt{evolstage\_flame}. 
In Fig.~\ref{fig:moedas24_seismic} we compare the seismic quantities predicted by \texttt{seca} and reference values computed from the masses and radii reported by \cite{Moedas24}, adopting effective temperatures from \textit{Gaia}. In Fig.~\ref{fig:li20_seismic} we compare the seismic quantities predicted by \texttt{seca} and values reported by \cite{Li20}.
In Fig.~\ref{fig:moedas24_class} we present the \texttt{seca} classification for MS stars of \cite{Moedas24}. In a parallel way, in Fig.~\ref{fig:li20_seismic} and Fig.~\ref{fig:li20_class} we present the asteroseismic parameters derived with \texttt{seca} the classification for the SG stars of \cite{Li20}. In Fig.~\ref{fig:vrard25_seismic} we present the comparison of the derived and measured asteroseismic parameters for the certain RGB stars of \cite{Vrard25}, with all stars being identified unequivocally as RGB.

\begin{table*}
\centering
\small
\caption{Percentage of classifications as a function of the \textit{Gaia} DR3 FLAME evolutionary-stage parameter for the evolved star sample. Percentages are relative to the number of stars in each \texttt{evolstage\_flame} interval; the final column gives the fraction classified as SG, SG--RGB, or RGB.}
\label{Tab:FLAMEstage_seca}
\begin{tabular}{lrrrrr|r}
\hline
\texttt{evolstage\_flame} & MS & MS--SG & SG & SG--RGB & RGB & Evolved \\
\hline
350--390 & 100.0 & 0.0 & 0.0 & 0.0 & 0.0 & 0.0 \\
390--450 & 55.3 & 9.7 & 35.0 & 0.0 & 0.0 & 35.0 \\
450--500 & 0.0 & 3.2 & 74.3 & 9.5 & 12.9 & 96.8 \\
\hline
\end{tabular}
\end{table*}

\end{appendix}

\end{document}